\documentclass[doublespacing,twoside,12pt]{article}
\usepackage{amsbsy,amsmath,amssymb,amsthm,bm,color,dashrule,extarrows,float,graphicx,lineno,longtable,lscape,mathrsfs,multicol,multirow,placeins, tabu,threeparttable,times,verbatim}%,showlabels}
\usepackage[figuresright]{rotating}

\usepackage[sf,tiny,center]{titlesec}
\usepackage[authoryear]{natbib}
\usepackage{setspace}
\usepackage[margin=0.8in]{geometry}

\usepackage{amsmath} %align %arg max

\usepackage{authblk}

\usepackage{enumitem}
\usepackage{booktabs}
\usepackage{graphicx} %
\usepackage{subcaption}

\usepackage{algorithm}

\usepackage{graphicx}

\usepackage{booktabs}

\usepackage{algpseudocode}
\usepackage{booktabs}
\usepackage{multirow}
\usepackage{booktabs}
\usepackage{siunitx}
\usepackage{etoolbox}
\usepackage[table]{xcolor}
\usepackage[english]{babel}
\usepackage{caption}
\usepackage{adjustbox}
\usepackage{array}
\newtheorem{theorem}{Theorem}

\usepackage{enumitem}
\usepackage[colorlinks,citecolor=blue,urlcolor=blue]{hyperref}
\newcommand{\bw}{{\bm w}}

\newcommand{\bX}{{\bm X}}

\newcommand{\bx}{{\bm x}}

\newcommand{\bq}{{\bm q}}

\newcommand{\bbeta}{{\bm\beta}}

\newcommand{\bgamma}{{\bm\gamma}}

\renewcommand{\baselinestretch}{1.5}

\def\*{$\!\!^{^{^{\displaystyle *}}}$}

\def\bar{\overline}

\def\bqe{\begin{eqnarray}}
\def\bq{\begin{equation}}
\def\boxit#1{\vbox{\hrule\hbox{\vrule\kern6pt\vbox{\kern6pt#1\kern6pt}\kern6pt\vrule}\hrule}}

\def\eq{\end{equation}}
\def\eqe{\end{eqnarray}}
\def\hat{\widehat}

\def\singlespace{\def\baselinestretch{1}\@normalsize}
\def\squarebox#1{\hbox to #1{\hfill\vbox to #1{\vfill}}}

\def\tilde{\widetilde}

\newtheorem{assumption}{\bf Assumption}%[section]

\newtheorem{Rem}{\underline{\bf Remark}}

\allowdisplaybreaks
\DeclareGraphicsExtensions{.eps,.ps,.jpg,.bmp}
\makeatletter
\titleformat*{\subsection}{\itshape\filcenter}
\def\E{ {\sf E}}

\newcounter{cond}[section]
\title{Conditional Quantile Treatment Effects: Feasible Model Averaging under Model Uncertainty}

\author[a]{Wei Zhao}
\author[a]{Hui Gong}
\author[b]{Jun Liao}
\author[c]{Alan T. K. Wan}

\affil[a]{Zhongtai Securities Institute for Financial Studies, Shandong University}
\affil[b]{Center for Applied Statistics and School of Statistics, Renmin University of China}
\affil[c]{Department of Decision Analytics and Operations, City University of Hong Kong}

\begin{document}
\setlength{\baselineskip}{19pt}

\date{\today}
\date{}

\maketitle

\begin{abstract}

Targeting interventions requires understanding how treatment effects vary across the outcome distribution, but estimates of conditional quantile treatment effects (CQTEs) can be unstable under model uncertainty. We propose a data-driven model averaging framework for robust CQTE estimation. To address the infeasible optimal averaging criterion based on unobserved counterfactual outcomes, we construct a feasible proxy and choose averaging weights by cross-validation under quantile loss. We show that the procedure is asymptotically optimal when all candidate models are misspecified and consistent for the true CQTE when the candidate set contains correctly specified models. Simulations demonstrate improved performance relative to model selection and existing averaging methods. In an application to the Job Corps program, the method reveals substantial heterogeneity in earnings gains across quantiles and participant characteristics, leading to more robust targeting insights. The framework provides a practical way to incorporate model uncertainty into distributional causal analysis and support more robust policy and management decisions.
\end{abstract}

\textbf{Keywords:} Conditional quantile treatment effects; Model averaging; Model uncertainty;  Policy evaluation

\section{Introduction}\label{sec:intro}

Decision makers often evaluate interventions in settings where the key question is not only whether a program works on average, but also who benefits and where in the outcome distribution those benefits arise. This issue is especially important when interventions target heterogeneous populations and when resources for service provision are limited. In workforce development, administrators may care about whether a training program improves outcomes for the most disadvantaged participants, whether gains are concentrated in the middle of the earnings distribution, or whether the program mainly benefits individuals who are already relatively well positioned in the labor market. Such distributional information is directly relevant for targeting, counseling, and resource allocation.

These considerations are particularly salient in programs such as Job Corps \citep{schochet2008,bodorycausalweight}, a large federally funded residential training program for disadvantaged youth in the United States. A broad literature highlights the importance of skill formation and interventions targeted at disadvantaged populations \citep{Heckman2006}, while evidence from active labor market policies shows that program effects can vary substantially across contexts and participant groups \citep{CardKluveWeber2018}. In such settings, average treatment effects provide only a partial basis for decision making. As \citet{BitlerGelbachHoynes2006} shows, focusing only on mean effects can miss substantively important distributional consequences of policy interventions.

Conditional quantile treatment effects (CQTEs) provide a natural framework for studying this kind of heterogeneity. Rather than summarizing an intervention through a single average contrast, they reveal how treatment shifts the outcome distribution across quantiles. This perspective has become an important part of causal inference and program evaluation; see, for example, \citet{Abadie2002}, \citet{firpo2007}, and \citet{FrolichMelly2013}. More recent work has extended CQTE analysis to settings involving high-dimensional methods, debiased inference, and machine-learning-based procedures \citep{ChengLiu2022,giessing2023,kallus2024}. These developments have greatly improved the ability of researchers to study treatment heterogeneity beyond the mean.

In practice, however, CQTE estimation is often sensitive to model uncertainty. Empirical conclusions may depend on which covariates are included, whether interactions or nonlinear terms are allowed, and how the conditional outcome relationship is specified. When multiple models appear plausible, relying on a single selected specification can produce unstable conclusions about who benefits from treatment and at which parts of the outcome distribution. In applications such as Job Corps, this is not merely a technical concern: different  specifications can imply different targeting recommendations and different assessments of where scarce program resources should be allocated.

A natural way to address this problem is through model averaging, which combines information across competing specifications rather than committing to a single model. A substantial literature shows that model averaging can improve estimation and prediction under model uncertainty \citep{Hansen2007,wan2010least,hansen2012,xie.ms:2022, zhang.ijoc:2025,  jma.ijoc:2026}. Related work has also developed averaging methods for quantile regression and quantile prediction \citep{lu2015jackknife,wang2021,Lee2023}. More recent studies have begun to apply model averaging ideas in treatment-effect settings \citep{RollingYang2019,Zhao2024,Wei2025}. However, existing work has focused primarily on mean treatment effects or other heterogeneous-effect settings. CQTEs under model uncertainty remain largely unexplored.

This paper addresses this gap by developing a data-driven model averaging framework for estimating CQTEs when multiple candidate models are plausible. The main challenge is that the ideal averaging criterion depends on individual-level counterfactual outcomes, but only one potential outcome is observed for each unit.  {To obtain a feasible procedure, we use matched outcomes to approximate the unobserved counterfactual outcomes and then select averaging weights through cross-validation tailored to quantile loss.
This strategy raises nontrivial theoretical challenges. Matching introduces approximation error in the proxy treatment effect and also induces dependence through the reuse of matched observations. Moreover, compared with     conditional average treatment effects, estimating  CQTEs is more delicate because the quantile loss depends not only on the deviation of an estimator from its target quantity but also on the  individual treatment effects. As a result, establishing the large-sample properties of the proposed procedure requires both controlling the matching discrepancy and conducting a more delicate analysis of the dependence induced by matching.}
%To address this difficulty, we construct a feasible proxy criterion and use it to choose averaging weights through cross-validation tailored to quantile loss.

Our paper makes three contributions.
First, we incorporate model uncertainty into CQTE estimation, thereby linking distributional causal evaluation to the model averaging literature. This extension is  important because managerial and policy decisions often depend not only on whether an intervention works on average, but also on where in the outcome distribution the gains occur and for whom. In such settings, conclusions about treatment heterogeneity can be highly sensitive to specification choices. By accounting explicitly for model uncertainty, our framework delivers a more robust basis for targeting, program design, and distributional evaluation.

Second, we develop a feasible weight-selection procedure for CQTE estimation in settings with unobserved counterfactuals and multiple candidate quantile models. The main implementation challenge is that the ideal averaging criterion depends on counterfactual outcomes that are not observed in practice. {We address this problem by constructing a data-driven proxy based on matched outcomes and using it to choose averaging weights. Our procedure makes model averaging feasible  for CQTE analysis and broadens its practical applicability.}

Third, we provide a comprehensive theoretical and empirical evaluation of the proposed approach. Theoretically, we establish asymptotic properties of the proposed estimator.   When all candidate models are misspecified, we demonstrate that  the proposed model averaging procedure is asymptotically optimal in the sense of minimizing the out-of-sample prediction error, and that the selected weights  converge to the infeasible optimal weights.  When the candidate set contains correctly specified models, we show that the total weight assigned to the correctly specified models converges to one, characterize the rate at which the weights on misspecified models converge to zero, and establish the consistency of the resulting CQTE estimator. Empirically, we show in simulations that it performs favorably relative to model selection and existing averaging alternatives, and demonstrate in the Job Corps application that the proposed method improves predictive performance and reveals substantial heterogeneity in earnings gains across quantiles and participant characteristics, yielding useful insights for targeting and program design.

More broadly, our results suggest that credible distributional evaluation should address not only heterogeneity in treatment effects, but also uncertainty in the models used to estimate that heterogeneity. For managers and policy makers who must make targeting and allocation decisions based on estimated distributional impacts, ignoring model uncertainty can generate avoidable decision risk. By explicitly incorporating model uncertainty into CQTE estimation, our framework provides a more robust basis for empirical decision making.

The remainder of the paper is organized as follows. Section \ref{sec:literature} reviews the related literature. Section \ref{sec:model} introduces the setup and identification framework. Section \ref{sec:method} presents the proposed model averaging estimator. Section \ref{sec:theory} develops the asymptotic theories. Section \ref{sec:simulation} reports simulation results. Section \ref{sec:realdata}  presents the Job Corps application. Section \ref{sec:discussion} concludes. Detailed proofs and additional simulation and empirical results are reported in the Supplementary Material.

\section{Related Literature}\label{sec:literature}

This paper relates to three strands of literature.

First, it relates to the literature on quantile treatment effects and distributional program evaluation. Prior work developed identification and estimation strategies for quantile treatment effects in instrumental-variable, selection-on-observables, and endogenous-treatment settings \citep{Abadie2002,AbadieAngristImbens2002,firpo2007,FrolichMelly2013}.  Recent work extended this literature to modern estimation settings,  including multiply robust procedures, regression-adjusted estimation, debiased inference, machine-learning methods, and high-dimensional regularization \citep{ChengLiu2022,ZhangYang2023,jiang2023,giessing2023,kallus2024}. Our paper contributes by explicitly addressing model uncertainty in quantile-based causal analysis.

Second, our paper relates to the literature on model averaging. A large body of work showed that averaging across candidate models can improve robustness relative to selecting a single specification, both in classical regression settings and in more flexible high-dimensional environments \citep{yang2001,Hansen2007,hansen2012,ando2014,liao2019,Liao2021}.  Related work has extended model averaging to quantile regression and quantile prediction under model uncertainty. For instance, \citet{lu2015jackknife} proposed jackknife model averaging for quantile regression, \citet{wang2021} studied averaging in high-dimensional quantile regression, \citet{Lee2023} developed complete subset averaging, \citet{you2024quantile} considered composite quantile model averaging, and \citet{Tu2025} studied quantile prediction under structural instability and model uncertainty. In contrast to this literature, our focus is not on outcome prediction, but on the causal estimation of CQTEs.

Third, our work relates to the emerging literature on treatment-effect estimation under model uncertainty. \citet{RollingYang2019} studied combining estimates of conditional treatment effects across models, and \citet{Zhao2024} developed model averaging for treatment effect estimation in a mean-effect setting. More recent studies extended averaging ideas to heterogeneous treatment effect settings under additive models \citep{Lina2025}, heteroskedasticity \citep{Wei2025}, and proximity matching \citep{Zhao2025}. These studies showed that accounting for model uncertainty could improve treatment-effect estimation, but they focused primarily on mean effects or alternative heterogeneity frameworks. Our paper extends this line of research to CQTEs, where the target is distributional and the relevant loss depends on unobserved counterfactual outcomes.

Specifically, our theoretical analysis faces two major challenges. First, quantiles do not generally possess the additivity property that holds for means. Without additional restrictions, the quantile of the difference between two potential outcomes is not equal to the difference of their marginal quantiles. This feature complicates the theoretical analysis of the averaging weights and poses difficulties for establishing their asymptotic. {Second, the feasible weight-selection criterion is constructed using a proxy for the unobserved counterfactual outcomes. As a result, the feasible criterion is evaluated using matched treatment-effect proxies, whereas the infeasible benchmark is defined in terms of  true treatment effects.  This mismatch complicates the theoretical justification of the weight selection procedure.
A related issue also appears in \citet{Lina2025}, which studied matching-based model averaging for conditional average treatment effects. However, the quantile setting considered in this paper is more demanding because, unlike squared loss in mean regression, the quantile check loss depends not only on the discrepancy between an estimator and its target but also on the individual treatment effects.  Therefore, establishing asymptotic properties requires not merely handling the matching discrepancy, but a more careful analysis of the dependence induced by the matching step.}

\section{Problem Setup and Estimand}\label{sec:model}
In this paper, we study estimation of the CQTE for a binary treatment. Let $\mathcal{S}_n=\{(Y_i,D_i,\bX_i): i=1,\ldots,n\}$
denote an independent and identically distributed (i.i.d.) sample of size $n$, where $Y_i \in \mathbb{R}$ is the observed outcome, $D_i \in \{0,1\}$ is the treatment indicator, and $\bX_i=(X_{i1},\ldots,X_{ip})^\top \in \mathbb{X}\subset \mathbb{R}^p$ is the full vector of observed covariates for individual $i$.
For each individual $i$, let $Y_i(1)$ and $Y_i(0)$ denote the potential outcomes under treatment and control, respectively. The observed outcome is related to the potential outcomes through $Y_i = D_i Y_i(1) + (1-D_i) Y_i(0)$.  For notational simplicity, we use $Y(d), Y, D,\bX$ to denote the corresponding population-level random variables, where $d\in\{0,1\}$, and reserve the subscript
$i$ for sample observations.

For a  covariate value $\bx \in \mathbb{X}$ and quantile index $\tau \in (0,1)$, define the treatment-specific conditional quantile function as
$Q_d(\tau;\bx)=\inf \left\{ y \in \mathbb{R} : F_{Y(d)\mid \bX}(y \mid \bx) \ge \tau \right\},
 d=0,1,$
where $F_{Y(d) | \bX} $ denotes the corresponding conditional distribution function of $Y(d)$ given $\bX$.
The CQTE is then defined by
\begin{equation}\label{cqte}
\Delta(\tau;\bx)=Q_1(\tau;\bx)-Q_0(\tau;\bx).
\end{equation}

Identification of the CQTE relies on the following standard assumptions. The consistency condition is  embedded in the observed-data representation above and is restated here for completeness.

\begin{assumption}\label{ass1}
(Consistency). The observed outcome equals the potential outcome under the realized treatment; that is,
$Y = D Y(1) + (1-D)Y(0)$.
\end{assumption}

\begin{assumption}\label{ass2}
(Unconfoundedness). The treatment assignment is conditionally independent of the potential outcomes given the covariates,
$
    \bigl(Y(1),Y(0)\bigr)\perp D \mid \bX.
$
\end{assumption}

\begin{assumption}\label{ass3}
    (Overlap). There exists a constant $ 0 < \rho < 1 $, such that $\rho \le P ( D=1 | \bX = \bx) \le  1 - \rho $ for all $\bx\in \mathbb{X}$.
\end{assumption}

Under Assumptions \ref{ass1}--\ref{ass3}, the conditional quantile functions of the treated and control potential outcomes are identified from the observed data, and consequently the CQTE is identified as their difference. This suggests a natural estimation strategy: estimate the two conditional quantile functions separately within the treated and control groups, and then take the difference between the resulting fitted conditional quantiles.

However, a central challenge in CQTE estimation is model uncertainty. In practice, multiple quantile specifications may be plausible, and estimated heterogeneous treatment effects can vary substantially across them. %This challenge is especially important in observational studies, where including a more extensive set of covariates may strengthen the credibility of identification but also increases model uncertainty.
We address this issue by proposing a model averaging approach for  CQTE estimation that combines information across candidate quantile models.

\section{Model Averaging for CQTE Estimation}\label{sec:method}

\subsection{Candidate models and model averaging estimator}\label{sec:candidate}

We implement the proposed approach using a collection of $M$ candidate quantile specifications based on different subsets of the available covariates.  Let $\bX_i$ denote the full covariate vector for observation $i$, and let $\bX_i^{(m)}$ be the $p_m$-dimensional subvector of $\bX_i$ included in the candidate model $m$, $m=1,\dots,M$. These models represent alternative specifications for capturing outcome variation and treatment effect heterogeneity across covariate profiles.

With each candidate model $m$, we approximate the treatment-specific conditional quantile functions  for the treated and control groups using linear quantile specifications.  Specifically, for $d=0,1$,
\begin{equation}\label{candidate_quantile_model}
Q_d^{(m)}(\tau;\bx)=\bx^{(m)\top}\bbeta_d^{(m)}(\tau),
\end{equation}
where  $\bbeta_d^{(m)}(\tau)$ is the model-specific quantile regression coefficient vector and $\bx^{(m)}$ is  the  subvector of  $\bx$ in model $m$. We treat this specification as a working model for approximating the conditional quantile function rather than as a claim that any single candidate model is correctly specified.

We estimate $\bbeta_d^{(m)}(\tau)$ by standard quantile regression within treatment group $d$, that is,
\begin{equation*}
\hat{\bbeta}_d^{(m)}(\tau)=\arg\min_{\bbeta\in\mathbb{R}^{p_m}}\sum_{i:D_i=d}
\rho_\tau\!\left(Y_i-\bX_i^{(m)\top}\bbeta\right),
\end{equation*}
where $\rho_\tau(u)=u\{\tau-\mathbf{1}(u\leq0)\}$ is the check loss function.
This yields the model-specific CQTE estimator for $\bx \in \mathbb{X}$,
\begin{equation}
\hat{\Delta}^{(m)}(\tau;\bx)=\bx^{(m)\top}\hat{\bbeta}_1^{(m)}(\tau)
-\bx^{(m)\top}\hat{\bbeta}_0^{(m)}(\tau).
\end{equation}

We then combine the model-specific CQTE estimators through  model averaging. Let $\mathcal{W}= \left\{ \bw = (w_1,\dots,w_M)^\top \in [0,1]^M,\ \sum_{m=1}^M w_m =1  \right\}$ denote the  admissible weight set.
For any $\bx\in\mathbb{X}$ and $\bw \in\mathcal{W}$, the model averaging estimator for $\Delta(\tau;\bx)$ is defined as
\begin{equation}\label{ma.delta}
\hat{\Delta}(\tau;\bx,\bw)
=
\sum_{m=1}^M w_m \hat{\Delta}^{(m)}(\tau;\bx).
\end{equation}
This formulation allows the estimator to aggregate information across multiple plausible specifications instead of relying on a single selected model. The remaining step is to determine the weight vector
 $\bw$, which we will address in the next subsection.

\subsection{Weight selection}\label{sec:weight}
The performance of the model averaging  estimator $\hat{\Delta}(\tau;\bx,\bw)$ depends critically on the choice of the weight vector $\bw$. We therefore develop a data-driven procedure for determining these weights. We begin with an oracle criterion that would be appropriate if the individual treatment contrasts were observed. We then construct a feasible criterion by using a matching-based proxy for the unobserved contrasts and the cross-validated check loss to assess candidate weight vectors.

Specifically, let
$\alpha_i^* = Y_i(1)-Y_i(0)$
denote the individual treatment contrast. If $\alpha^{*}_i$ were observable, a natural oracle criterion for a fixed quantile level $\tau$ would be
\begin{equation}
L_n(\bw,\tau) =\frac{1}{n}\sum_{i=1}^n\rho_\tau\!\left(\alpha_i^*-\hat{\Delta}(\tau;\bX_i,\bw)\right).
\label{org.loss}
\end{equation}
The oracle optimal weight vector would therefore be defined as the minimizer of $L_n(\bw,\tau)$ over $\bw\in\mathcal{W}$.

\begin{Rem}
In general, the difference between the conditional quantiles of the potential outcomes, $Q_1(\tau;\bx)-Q_0(\tau;\bx)$,
does not coincide with the conditional $\tau$-quantile of the individual treatment contrast, $Q_{\alpha^*}(\tau;\bx)$.
Hence, the oracle criterion in \eqref{org.loss} does not automatically target the same object as the CQTE. However, under Assumptions \ref{ass1}--\ref{ass3} and Assumption \ref{ass4} stated in Section~\ref{sec:theory}, we have $Q_1(\tau;\bx)-Q_0(\tau;\bx)=Q_{\alpha^*}(\tau;\bx).$
Under these conditions, the loss function in \eqref{org.loss} has a natural and intuitive interpretation, since minimizing it amounts to directly targeting the CQTE through the quantile of the individual treatment contrast.
\end{Rem}

Although the criterion in \eqref{org.loss} is appealing, it cannot be implemented directly because $\alpha_i^*$ is not observed.
To obtain a feasible approximation,
we  replace $\alpha_i^*$ with a matching-based proxy constructed from nearest-neighbor matching with replacement \citep{RosenbaumRubin1985,imbens2006,Yang2014}. Specifically, for each observation $i$, we impute the missing potential outcome using a matched counterpart from the opposite treatment group with similar covariates, and use the resulting matched difference to proxy for the individual treatment contrast.

To form matches, we first standardize each covariate by subtracting its sample mean and dividing by its sample standard deviation, and let $\tilde{\bX}_i$ denote the resulting standardized covariate vector. We then measure similarity between observations $i$ and $i'$ by the Euclidean distance $\mathrm{dist}(\tilde{\bX}_i,\tilde{\bX}_{i'})$. Let $I_1=\{i:D_i=1\}$ and $I_0=\{i:D_i=0\}$ denote the treated and control groups, respectively. For each observation $i$, define its matched counterpart $i^*$ as the nearest neighbor in the opposite treatment group, that is,
\begin{equation*}
i^*=
\begin{cases}
\arg\min_{i' \in I_1}\mathrm{dist}(\tilde{\bX}_i,\tilde{\bX}_{i'}), & \text{if } i \in I_0,\\
\arg\min_{i' \in I_0}\mathrm{dist}(\tilde{\bX}_i,\tilde{\bX}_{i'}), & \text{if } i \in I_1.
\end{cases}
\end{equation*}

We then define the proxy for $\alpha_i^*$ as
$
\tilde{\alpha}_i = (2D_i-1)(Y_i-Y_{i^*}),
$
so that $\tilde{\alpha}_i = Y_i-Y_{i^*}$ for treated observations and $\tilde{\alpha}_i = Y_{i^*}-Y_i$ for control observations.
The feasible criterion $\tilde{L}_n(\bw,\tau)$ is obtained by replacing $\alpha_i^*$ in  \eqref{org.loss} with $\tilde{\alpha}_i$,
\begin{equation*}
\tilde{L}_n(\bw,\tau)=\frac{1}{n}\sum_{i=1}^n \rho_\tau\!\left(\tilde{\alpha}_i-\hat{\Delta}(\tau;\bX_i,\bw)\right).
\end{equation*}

Although $\tilde{L}_n(\bw,\tau)$ is operational, selecting weights by minimizing the in-sample criterion directly may lead to overfitting. We therefore adopt a $K$-fold cross-validation procedure to determine the weight vector. Specifically, we partition the sample into $K$ mutually exclusive folds $\mathcal{O}_1,\dots,\mathcal{O}_K$ of  equal size. For each fold $k$, the observations in $\mathcal{O}_k$ are treated as a validation sample, while the remaining observations are used to estimate the model-specific CQTEs and construct the model averaging estimator. Let $\tilde{\Delta}^{(-k)} (\tau;\bX_i,\bw)$ denote the resulting prediction for observation $i\in \mathcal{O}_k$, obtained without using observations in fold $k$.
The cross-validation criterion is then defined as
\begin{equation}\label{cv.checkloss}
    \textrm{CV} (\bw,\tau) =  \frac{1}{n} \sum_{k=1}^{K} \sum_{i\in\mathcal{O}_k}\rho_\tau \left\{\tilde{\alpha}_i - \tilde{\Delta}^{(-k)}(\tau;\bX_i,\bw)  \right\},
\end{equation}
and the selected weight vector is given by
\begin{equation}
    \hat{\bw}_\tau =\arg\min_{\bw \in\mathcal{W}} \textrm{CV} (\bw,\tau).
\end{equation}
The final  model averaging CQTE estimator for $\bx\in\mathbb{X}$ is then obtained by $\hat{\Delta}(\tau;\bx,\hat{\bw}_\tau)$.

\section{Asymptotic Properties}\label{sec:theory}

In this section, we study the asymptotic properties of the proposed method. All limiting processes discussed hereafter are under $n\to\infty$. We assume that the number of candidate models, $M$, is fixed. In Section \ref{sec:asymptotic optimality}, we prove the asymptotic optimality of our model averaging procedure. In Section \ref{sec:weight convergence}, we investigate the convergence rate of the weight estimator tending to the infeasible optimal weight vector when all candidate models are misspecified, and demonstrate the consistency of the resulting weights and the model averaging estimators when correct models are included in the candidate model set.

\subsection{Asymptotic optimality }\label{sec:asymptotic optimality}
Quantile regression, which models the effect of covariates on the conditional distribution of the response variable, provides a natural framework for studying the CQTE. Accordingly, we assume the following quantile model of the potential outcomes,
\begin{equation}\label{model setup}
    Y_i (d)  = Q_d (\tau ; \bX_i ) + \varepsilon_i (d,\tau), \quad d=0,1,
\end{equation}
where $Q_d (\tau ; \bX_i )$ is the conditional $\tau$-th quantile of $Y_i (d)$ given $\bX_i$, and $\varepsilon_i (d,\tau)$ is the random error satisfying the quantile restriction $P ( \varepsilon_i (d,\tau) \leq 0 | \bX_i ) = \tau$, $ d =0 ,1$. Here, no restriction is imposed on the functional form of $Q_d(\tau;\bX_i)$. We further assume that the random errors are independent across individuals, that is, $\varepsilon_i(d,\tau)\perp \varepsilon_j(d',\tau)$ for all $i\neq j$ and $d,d'\in\{0,1\}$.
For the same individual, however, we allow $\varepsilon_i(0,\tau)$ and $\varepsilon_i(1,\tau)$ to be correlated.

Let $(Y_{n+1}, D_{n+1},\bX_{n+1})$ be an independent copy of $(Y_i, D_i, \bX_i)$. Here, we allow that no candidate model is correctly specified. Moreover, we allow the dimension of covariates, $p$, to increase with sample size, $n$. Define the out-of-sample quantile treatment effect prediction error as follows
\begin{equation}\label{fpe}
    \textrm{FPE}_n(\bw,\tau)=\E \Big[ \rho_{\tau} \left\{ \alpha_{n+1}^{*} - \hat{\Delta}(\tau;\bX_{n+1},\bw) \right\} \Big| \mathcal{S}_n \Big].
\end{equation}
We first prove the asymptotic optimality of our proposed model averaging method in terms of minimizing the $\textrm{FPE}_n (\bw ,\tau)$ defined in (\ref{fpe}).

To proceed, we first give some notations. Let $f_{d}(\cdot | \bX_i)$ and $F_{d} (\cdot | \bX_i)$ denote the conditional probability density function (PDF) and cumulative distribution function (CDF) of $\varepsilon_i(d,\tau)$ given $\bX_i$, respectively for $d=0,1$. Further, denote $f_{\eta^{*}} ( \cdot | \bX_i )$ and $F_{\eta^{*}} ( \cdot | \bX_i )$ as the conditional PDF and CDF of $\eta^{*}_i$ given $\bX_i$, where $\eta^{*}_i (\tau) = \varepsilon_i ( 1 , \tau) - \varepsilon_i (0,\tau)$. For simplicity, we suppress the dependence of $\eta^{*}_i (\tau) $ on $\tau$. Denote $f_{Y(d) | \bX} (\cdot | \bX_i)$ as the conditional PDF of $Y_i (d)$ given $\bX_i$ for $d=0,1$. Define the pseudo-parameter under treatment $d$ as
\begin{equation}
    \bbeta^{*(m)}_d (\tau) =\arg\min_{\bbeta\in\mathbb{R}^{p_m}}\E \Big[ \rho_\tau \!\left(Y_i-\bX_i^{(m)\top}\bbeta\right) \Big|D_i=d \Big].
\end{equation}
For $m=1,2,\dots,M$, we define
\begin{align*}
    A_{d,(m)} ={}& \E \Big[ f_{d} (- u_{i,d,(m)} | \bX_i) \bX^{(m)}_i \bX^{(m) \top}_i \Big| D_i=d \Big] \\
    ={}& \E \Big[ f_{Y(d) | \bX} (\bX^{(m) \top}_i \bbeta^{* (m)}_d (\tau) | \bX_i)  \cdot \bX^{(m)}_i \bX^{(m) \top}_i \Big| D_i=d \Big],
\end{align*}
and
\begin{equation*}
    B_{d,(m)} = \E \Big[ \psi_{\tau}^2 \left\{ \varepsilon_i(d , \tau)+ u_{i,d,(m)} \right\}  \cdot \bX^{(m)}_i \bX^{(m) \top}_i \Big| D_i=d \Big],
\end{equation*}
where $u_{i,d,(m)} = Q_d ( \tau ; \bX_i ) - \bX^{(m) \top}_i \bbeta^{* (m)}_d (\tau)$ and $\psi_{\tau} (u) = \tau - \mathbf{1}(u\leq0) $. Let $\bar{p} = \max\limits_{1 \leq m \leq M} p_m$. For a matrix $\bm{A}$, let $\lambda_{\max}(\bm{A}) $ and $\lambda_{\min}(\bm{A})$  denote its largest and smallest eigenvalues, respectively.

To characterize heterogeneity in individual treatment effects, we  introduce a rank-based representation of the potential outcomes. Conditional on the observed characteristics $\bX = \bx$, the potential outcomes $Y(0)$ and $Y(1)$ satisfy $Y(d) = Q_d(U_d ; \bx), d=0,1$ for some  $U_d \sim U(0,1)$. Moreover, the  individual treatment effect $\alpha^* =Y(1)-Y(0)$ satisfies $\alpha^* = Q_{\alpha^*} (U_{\alpha^*}; \bx)$ for some $U_{\alpha^*} \sim U(0,1)$, where $Q_{\alpha^*}(\tau;\bx)$ denotes the conditional quantile function of  $\alpha^*$ given $\bX=\bx$. We will refer to $U_d$ and $U_{\alpha^{*}}$ as rank variables, which determine the relative ranking of individuals in terms of potential outcomes and treatment effects.

We make the following assumptions for Theorem \ref{theorem1}.

\begin{assumption}\label{ass4}
    (Rank Invariance) %Conditional on the observed characteristics $\bX = \bx$, the latent outcomes $Y(d)$, and their difference $\alpha^{*}$ can be related to their quantile functions $Q_d(U_d ; \bx), d=0,1$ and $Q_{\alpha^*} (U_{\alpha^*}; \bx)$, where $U_d \sim U(0,1)$ and $U_{\alpha^*} \sim U(0,1)$.
    \begin{enumerate}
        \item [ (i) ] $Q_d (\tau ; \bx),d=0,1$, and $Q_{\alpha^*} (\tau; \bx)$ are strictly increasing in $\tau$.

        \item [(ii)] $U_1 = U_0 = U_{\alpha^*} $.
    \end{enumerate}
\end{assumption}

\begin{assumption}\label{ass5}
  \begin{enumerate}
      \item [ (i) ]  $\bX$ is a $p \times 1$ vector of continuous covariates taking values in a   compact and convex support $\mathbb{X}\subset \mathbb{R}^p$, with density bounded and bounded away from zero on $\mathbb{X}$.

      \item [ (ii) ]  $\{Y_i,D_i,\bX_i\}_{i=1}^n$ are independent draws from the distribution of $ (Y,D,\bX)$.

      \item [ (iii) ]  For each $d=0,1$ and $\tau \in (0,1)$, the conditional quantile function $Q_d(\tau \mid \bx)$ is Lipschitz continuous in $\bx$ on $\mathbb{X}$.
    \end{enumerate}
\end{assumption}

\begin{assumption}\label{ass6}
    \begin{enumerate}
        \item[(i)] $\{Y_i (d)\}_{i=1}^n$ is i.i.d. for each $d=0,1$.

        \item[(ii)]  For $d=0,1$, $P(\varepsilon_i(d,\tau)\leq 0 | \bX_i ) = \tau $,  $\E [ \varepsilon^{2}_i(d,\tau) | \bX_i ] = O(1)$. In addition, $\E [\rho_{\tau} (\eta^{*}_i)] > c_0 > 0$ for some positive constant $c_0$.

        \item[(iii)] For $d=0,1$, $\E [Q^{4}_d (\tau ; \bX_i)] < \infty $, $\lVert \bbeta^{* (m)}_{d} (\tau) \rVert = O(p^{1/2}_m)$, for $\ m=1,2,\dots, M$, and $\sup\limits_{j \geq 1} \E (X^{4}_{ij}) \leq c_{x}$ for some constant $c_x < \infty$.

    \end{enumerate}
\end{assumption}

\begin{assumption}\label{ass7}
    \begin{enumerate}
        \item [(i)] For $d=0,1$, $f_{Y(d) | \bX} ( \cdot | \bX_i)$ is almost surely continuous over its support and bounded above by a finite constant $c_f$.

        \item[(ii)] There exist positive constants $\underline{c}_{A(m)}$ and $\bar{c}_{A(m)}$,  possibly depending on $p_m$, such that for  $d=0,1$, $0 <  \underline{c}_{A(m)} \leq \lambda_{\min} (A_{d,(m)} ) \leq \lambda_{\max} (A_{d,(m)} ) \leq c_f \lambda_{\max}\Big( \E \Big[\bX^{(m)}_i \bX^{(m) \top}_i \Big] \Big) \leq \bar{c}_{A(m)} < \infty$.

        \item[(iii)] There exist positive constants $\underline{c}_{B(m)}$ and $\bar{c}_{B(m)}$, which may depend on $p_m$, such that for $d=0,1$, $0 < \underline{c}_{B(m)} \leq \lambda_{\min} (B_{d,(m)}) \leq \lambda_{\max} (B_{d,(m)}) \leq \bar{c}_{B(m)} < \infty $.

        \item[(iv)] $(\bar{c}_{A(m)} + \bar{c}_{B(m)} ) / p_m = O ( \underline{c}^2_{A(m)} )$.
    \end{enumerate}
\end{assumption}

\begin{assumption}\label{ass8}
Let $\bar{c}_{A}=\max\limits_{1 \leq m \leq M} \bar{c}_{A(m)}$.
    \begin{enumerate}
        \item [(i)] $ n^{-1/2} \bar{p} \bar{c}_{A} \log n = o(1) $.

        \item [ (ii) ] There exists some  $\delta\in(0,1)$, such that $ n^{\frac{\delta-1}{2}} (\bar{p} \log n) \log \{ \bar{p} \log n \} = o(1) $.
    \end{enumerate}
\end{assumption}

Assumption \ref{ass4} requires that, conditional on the observed covariates, the rank variables for the treated outcome, the control outcome, and the individual treatment effect coincide. In other words, the same latent factor determines an individual's relative position in the distributions of $Y(1)$, $Y(0)$, and $\alpha^*$.  Related assumptions have been widely discussed in \cite{Chernozhukov2005,Chernozhukov2006,Chernozhukov2008}. Relative to their framework, we further impose a stronger form of rank invariance. In particular, while \cite{Chernozhukov2005} assumes rank invariance only for the potential outcomes, we extend this requirement to the treatment effect itself. This stronger condition is to  identify the entire distribution of treatment effects, rather than only the marginal quantiles of the potential outcomes. Under Assumption \ref{ass4},  the CQTE  in (\ref{cqte}) can be interpreted as the conditional quantile of the treatment effect, which is critical for the validity of our model averaging approach. The plausibility of Assumption \ref{ass4} may increase as the conditioning set becomes richer, since conditioning on more relevant covariates can make individuals more comparable in terms of unobserved heterogeneity.

Assumption \ref{ass5}, which is standard in the matching literature \citep[e.g., ][]{imbens2006,imbens2011,Lina2025}, is used  to derive the asymptotic properties of the matching discrepancy. Assumptions \ref{ass6}--\ref{ass8} are standard regularity conditions in the quantile regression literature \citep{lu2015jackknife,wang2021,you2024quantile}. Assumption \ref{ass6}(ii) combines the conditional quantile restriction with a bounded conditional second-moment condition on the errors, while Assumption \ref{ass6}(i) and \ref{ass6}(iii) provide the independence and moment conditions needed in the proofs. Assumption \ref{ass7}(i) allows for conditional heteroskedasticity, and Assumption \ref{ass7}(ii)--(iii) are standard when regressors and quantile errors may be dependent.
Assumption \ref{ass7}(iv) is the same as that in \citet{lu2015jackknife}. It allows
$\bar{c}_{A(m)}$ and $\bar{c}_{B(m)}$ to diverge, and $\underline{c}_{A(m)}$ and $\underline{c}_{B(m)}$ to converge to zero with $p_m$, provided that these rates are slower than $p_m$. In addition, this
condition ensures the usual $\sqrt{p_m/n}$-consistency of the quantile regression estimator.
Assumption \ref{ass8} further restricts the growth of $\bar{p}$ and $\bar{c}_{A}$.

\begin{theorem}\label{theorem1}
     Under Assumptions \ref{ass1}--\ref{ass8}, we have
     \begin{equation}
         \frac{\textrm{FPE}_n(\hat{\bw}_\tau,\tau)}{\inf\limits_{\bw \in \mathcal{W} } \textrm{FPE}_n (\bw,\tau) } = 1 + o_p(1).
     \end{equation}
\end{theorem}

Theorem \ref{theorem1} shows that the proposed model averaging procedure is asymptotically optimal in the sense of minimizing the out-of-sample  prediction error for the quantile treatment effect among all feasible weighting schemes. This result  provides a theoretical guarantee for applying our method to CQTE prediction.

\begin{Rem}
Although asymptotic optimality based on out-of-sample prediction error is well established in the quantile model averaging literature \citep[e.g.,][]{lu2015jackknife,you2024quantile,Tu2025}, the treatment-effect setting introduces additional technical difficulties. Because the true treatment effect $\alpha^*$ is unobservable, our feasible cross-validation criterion is constructed using a matching-based proxy $\tilde{\alpha}$, whereas the infeasible prediction error is defined in terms of $\alpha^*$. This mismatch, together with the dependence induced by matching with replacement, requires a more delicate analysis.  To address these issues, we utilize the properties of matching estimators derived in \citet{imbens2006} to control the matching discrepancy, and extend their results to establish Lemma~4 in the Supplementary Material, which handles the dependence induced by matching. In addition, relative to the mean-effect setting \citep{Lina2025}, the quantile framework is more challenging: the quantile loss depends not only on the discrepancy between an estimator and its target but also on $\alpha^{*}$, while   the relevant counterfactual outcomes are inherently unobserved.   A more detailed characterization of the induced dependence is therefore needed to analyze the discrepancy between $\tilde{\alpha}$ and $\alpha^{*}$.
\end{Rem}

Although Theorem \ref{theorem1} establishes the asymptotic optimality in terms of minimizing $\textrm{FPE}_n(\bw,\tau)$,  its main limitation lies in the leading term $\E[\rho_\tau (\eta^{*}_{n+1})]$ contained in the prediction error. The presence of this term makes it difficult to distinguish the delicate differences among weight choices, which reduces the credibility of the optimality. Some prior work has therefore removed this leading term when discussing asymptotic optimality with all candidate models misspecified \citep[e.g., ][]{Hansen2008ma,Liao2021,Tu2025}. Motivated by this, and to make this result more convincing, we consider the following risk function that removes this leading term,
\begin{equation}\label{rn}
    R_n(\bw,\tau) = \E \Big[ \rho_{\tau} \left\{ \alpha_{n+1}^{*} - \hat{\Delta}(\tau;\bX_{n+1},\bw) \right\}  \Big| \mathcal{S}_n \Big] - \E[\rho_\tau (\eta^{*}_{n+1})].
\end{equation}
We then show that the proposed method is asymptotically optimal in minimizing $R_n (\bw,\tau)$.

Denote $R^{*}_n (\bw, \tau)=\E \Big[\rho_{\tau} \left\{ \alpha^{*}_{n+1}-\Delta^{*}(\tau ; \bX_{n+1} , \bw) \right\} - \rho_{\tau} (\eta^{*}_{n+1} ) \Big]$, where $ \Delta^{*}(\tau ; \bX_{n+1} , \bw) = \sum\limits_{m=1}^{M} w_m
\Delta^{* (m)} ( \tau ; \bX_{n+1})$ and $\Delta^{* (m)} ( \tau ; \bX_{n+1}) = \bX_{n+1}^{(m) \top} \left\{ \bbeta^{* (m)}_1 (\tau) - \bbeta^{* (m)}_0 (\tau) \right\}$. Let $\xi_n^{*} = \inf\limits_{\bw \in \mathcal{W}} R_n^{*} ( \bw , \tau ) $. We impose the following additional assumption to demonstrate the asymptotic optimality of the proposed method in the sense of minimizing $R_n (\bw,\tau)$.

\begin{assumption}\label{ass9}
(i) $\xi^{*}_n > 0$. \quad (ii) $ (\xi^{*}_n \log n)^{-1}  = o(1)$.
\end{assumption}

Assumption \ref{ass9}(i) is a standard assumption. Assumption \ref{ass9}(ii) requires that $\xi^{*}_n$  does not decay faster than $(\log n)^{-1}$. This assumption indicates that all candidate models are misspecified (i.e., $\xi^{*}_n \neq 0$), which is a common  requirement in the model averaging literature \citep{Hansen2007,hansen2012,zhang2023}.

\begin{theorem}\label{theorem2}
   Under Assumptions \ref{ass1}--\ref{ass9}, we have
    \begin{equation}
        \frac{ R_n (\hat{\bw}_\tau , \tau )}{\inf\limits_{\bw \in \mathcal{W}} R_n (\bw , \tau ) } = 1 + o_p(1).
    \end{equation}
\end{theorem}

Theorem \ref{theorem2} provides a more compelling optimality for the weights selected by the proposed method. That is, the selected weight vector $\hat{\bw}_\tau$ is asymptotically equivalent to the infeasible optimal weight vector that minimizes $R_n(\bw,\tau)$ when all candidate models are misspecified.

\subsection{Consistency of the Weights and the Model Averaging Estimator}\label{sec:weight convergence}

In Section \ref{sec:asymptotic optimality}, we study the asymptotic optimality of our proposed method.  In this section, we further investigate the rate at which $\hat{\bw}_{\tau}$  converges to the theoretically optimal weight vector under model misspecification. We also establish the consistency of the resulting weights and of the model averaging estimator when the candidate model set contains correctly specified models.

We first focus on the misspecified case. Define the optimal weight vector as $\bw^{0}_{\tau}=\arg \min\limits_{\bw \in \mathcal{W}} R^{*}_n ( \bw, \tau)$. In addition to Assumptions \ref{ass1}--\ref{ass9}, we impose the following additional assumption to establish the convergence rate of  $\hat{\bw}_\tau$.

\begin{assumption}\label{ass10}
    There exists some $\lambda > 0$, such that for any $\tilde{\bw}_{\tau} \in \mathcal{W}$ satisfying $||\tilde{\bw}_{\tau} - \bw^{0}_{\tau} || \geq n^{-\lambda}$, $R^{*}_n ( \tilde{\bw}_{\tau},\tau)/R^{*}_n (\bw^{0}_{\tau},\tau) \to \infty$.
\end{assumption}

 Assumption \ref{ass10} characterizes the local sharpness of the risk function $R_n^*(\cdot,\tau)$ in a neighborhood of the infeasible optimal weight vector $\bw^{0}_\tau$, which is a standard separation condition. It states that, if a weight vector deviates from the optimum, then its relative risk $R^{*}_n ( \tilde{\bw}_{\tau},\tau)/R^{*}_n (\bw^{0}_{\tau},\tau)$ diverges to infinity. This assumption ensures that the risk function has a sufficiently steep minimum at $\bw^{0}_\tau$, so that the risk incurred by such a deviation is non-negligible relative to that of the optimum. Hence, it guarantees the identifiability of the optimal weight vector.

\begin{theorem}\label{theorem3}
    Assume that $\bw^{0}_{\tau}$ is an interior point of $\mathcal{W}$. Then, under Assumptions \ref{ass1}--\ref{ass10},
    \begin{equation}
      \lVert \hat{\bw}_{\tau} - \bw^{0}_{\tau} \rVert =O_p( n^{-\lambda} ).
    \end{equation}
\end{theorem}

Theorem \ref{theorem3} gives the convergence rate of $\hat{\bw}_{\tau}$  to the infeasible optimal weight vector $\bw_{\tau}^{0}$, which depends on $\lambda$.  In particular, a larger $\lambda$ implies a faster convergence rate for $\hat{\bw}_\tau$.

We next consider the consistency of the resulting weights when correctly specified models are included in the candidate models. Specifically, let $\mathcal{M}_c\subseteq \left\{ 1,2, \dots, M \right\}$ denote the index set of  correctly specified models, and let $\hat{\theta}_{\tau} = \sum\limits_{ m \in \mathcal{M}_c } \hat{w}_{ \tau , m}$ be the total weights assigned to these models. Further, let $c_\tau$ be a positive constant satisfying $c_\tau < 1$, and let $\mathcal{W}_S = \left\{ \bw \in \mathcal{W} \ : \theta_{\tau}= \sum\limits_{ m \in \mathcal{M}_c} w_{ m} \leq c_\tau  \right\}$ be the subset of $\mathcal{W}$. Denote $\tilde{\xi}_n = \inf\limits_{ \bw \in \mathcal{W}_S} R_n^{*} ( \bw , \tau)$. We impose the following additional assumption to establish the asymptotic behavior of $\hat{\theta}_\tau$.

\begin{assumption}\label{ass11}
(i) $\tilde{\xi}_n > 0$. \quad (ii) $ (\tilde{\xi}_n \log n)^{-1}  = o(1)$.
\end{assumption}

Assumption \ref{ass11} imposes the restriction on the convergence rate of the minimum risk $\tilde{\xi}_n$, implying that when the total weights on the misspecified models have a positive lower bound, this minimum risk has an asymptotic behavior similar to $\xi^{*}_n$. The similar assumption can be found in \cite{zhang2023} and \cite{Tu2025}.

\begin{theorem}\label{theorem4}
   Under Assumptions \ref{ass1}--\ref{ass8}, and \ref{ass11}, if $\mathcal{M}_c$ is not empty, we have
       \begin{equation}
           \hat{\theta}_{\tau} \xrightarrow{p} 1.
       \end{equation}
\end{theorem}

Theorem \ref{theorem4} shows that, when correctly specified models are included in the candidate set, our proposed model averaging procedure asymptotically concentrates all weight on those models, thereby exhibiting model selection consistency.

We next analyze the convergence rate of the  weights assigned to  misspecified models. Hereafter, we consider the special case where the number of covariates, $p$, is fixed. Without loss of generality, suppose that the first $M_0$ models are misspecified, and the remaining models are correctly specified. Let $\hat{\bw}^{U}_{\tau} = (\hat{w}_{\tau,1},\dots,\hat{w}_{\tau,M_0})^{\top}$ denote the weight vector assigned to the misspecified models.

We impose the following additional assumption for Theorem \ref{theorem5}.

\begin{assumption}\label{ass12}
      For each $i=1,\dots,n$, $  |f_{\eta^{*}} (\cdot | \bX_i)| \leq c_1$ and $  |f^{'}_{\eta^{*}} (\cdot | \bX_i)| \leq c_1$ , where $c_1$ is a positive constant.
\end{assumption}

Assumption \ref{ass12} requires that the conditional density function of $\eta^{*}_i$ and its first derivative are bounded. A similar assumption can be found in \cite{lu2015jackknife}, \cite{wang2021} and \cite{Tu2025}.

\begin{theorem}\label{theorem5}
    Under Assumptions \ref{ass1}--\ref{ass8}, and \ref{ass11}--\ref{ass12}, if $\mathcal{M}_c$ is not empty, then
    \begin{equation}
        || \hat{\bw}^{U}_\tau || =O_p(n^{-1/(2p)} + n^{-1/4}).
    \end{equation}
\end{theorem}

Theorem \ref{theorem5} characterizes the rate at which the weights on misspecified models converge to zero.

\begin{Rem}
    Compared to the convergence rate established in \cite{Tu2025}, our result depends on the dimension of the covariates. This discrepancy highlights the fundamental challenges posed by the unobservability of the treatment effect. Since we estimate the treatment effect by matching, a matching discrepancy is inevitably introduced. Specifically, as established in \cite{imbens2006}, the matching discrepancy converges at a rate relying on $p$.
\end{Rem}

Based on these properties of the weights, we establish the consistency of the model averaging estimator.
\begin{theorem}\label{theorem6}
    Under Assumptions \ref{ass1}--\ref{ass8}, and \ref{ass11}--\ref{ass12}, if $\mathcal{M}_c$ is not empty, we have
    \begin{equation}
     \left| \hat{\Delta}(\tau; \bX_{n+1}, \hat{\bw}_\tau) - \Delta(\tau;\bX_{n+1}) \right|^2= O_p(n^{-1/p} + n^{-1/2}).
\end{equation}
\end{theorem}

Theorem \ref{theorem6} shows that our proposed model averaging estimator of the CQTE converges to the true CQTE when correctly specified models are included among the candidates. This theoretical result validates the use of our model averaging procedure as a robust and reliable tool for estimating the CQTE in the presence of model uncertainty.

\section{Simulation} \label{sec:simulation}

This section evaluates the finite-sample performance of the proposed model-averaging CQTE estimator relative to several benchmark methods. The simulation designs are intended to capture features that are empirically relevant for CQTE estimation, including high-dimensional covariates, model uncertainty, deliberate misspecification, and nonlinear outcome-covariate relationships. Across all scenarios, we vary the sample size and signal strength to examine how these features affect estimator performance.

\subsection{Simulation design}\label{sec:simulation DGP}
We consider four data-generating scenarios. The first scenario studies a high-dimensional setting with nested candidate models. The second and third scenarios move to a lower-dimensional environment and focus on misspecification and model uncertainty under nested and non-nested model spaces, respectively. The fourth scenario examines robustness when the relationship between covariates and outcome is nonlinear, while the candidate models remain linear.

\paragraph{Scenario 1: High-dimensional nested models.}
We begin with a high-dimensional linear design in which the observed outcome is generated as
\begin{equation*}
\begin{aligned}
Y_i = {} & D_i \left[ \upsilon \left(1 + \sum_{j=1}^{100} \frac{1}{j} X_{i,j}\right)
+ \left(1 + \sum_{j=1}^{100} \frac{1}{2j} X_{i,j}\right)\epsilon_{i}(1) \right] \\
& + (1-D_i) \left[ \upsilon \left(1 + \sum_{j=1}^{100} \frac{1}{2j} X_{i,j}\right)  + \left(1 + \sum_{j=1}^{100} \frac{1}{4j} X_{i,j}\right)\epsilon_{i}(0) \right], \quad i=1,\dots,n.
\end{aligned}
\end{equation*}
We generate $X_{i,j} \stackrel{\text{i.i.d.}}{\sim} N(0,1)$ for $j=1,\ldots,100$, set $P(D_i=1)=0.5$, and draw $\epsilon_{i}(d)  \sim N(0,1)$ independently of the covariates and treatment status for $d \in \{0,1\}$.

For the candidate model set, we follow \cite{hansen2012} and let $M=\lfloor 3n^{1/3} \rfloor$, where $\lfloor a \rfloor$ denotes the integer part of $a$. We then construct $M$ nested candidate models, where model $m$ includes the first $m$ covariates. In the matching step, nearest-neighbor matches are constructed using only the first $M$ covariates.
%To vary the difficulty of the design, we control $\upsilon$ to attain target values of  $R^2=1-Var (\varepsilon_i) / Var(Y_i)$, where $\varepsilon_i = D_i (1+\sum\limits_{j=1}^{100} \frac{1}{2}X_{i,j}) \varepsilon_{i,1} + ( 1 - D_i ) (1+\sum\limits_{j=1}^{100} \frac{1}{4}X_{i,j}) \varepsilon_{i,0}$, and consider $R^2$ values ranging from $0.1$ to $0.9$.

\paragraph{Scenario 2: Low-dimensional nested models.}
This scenario considers a lower-dimensional linear design and introduces deliberate misspecification through the candidate model set. The outcome is generated as
\begin{equation*}
\begin{aligned}
Y_i = {} & D_i \left[ \upsilon (1+\bX_i^\top \bgamma_1) + (1+\bX_i^\top \bm\iota_1)\epsilon_{i}(1) \right] \\
& + (1-D_i)\left[ \upsilon (1+\bX_i^\top \bgamma_0) + (1+\bX_i^\top \bm\iota_0)\epsilon_{i}(0) \right], \quad i=1,\dots,n.
\end{aligned}
\end{equation*}
where $\bX_i=(X_{i,1},\ldots,X_{i,5})^\top$, $\bgamma_1=(5,-5,3,-1,1)^\top$, $\bm\iota_1=(0.5,0.4,0.3,0.2,0.1)^\top$, $\bgamma_0=\frac{1}{2}\bgamma_1$, and $\bm\iota_0=\frac{1}{2}\bm\iota_1$. The covariates are independently generated from a standard normal distribution, and the treatment assignment and error distribution are the same as in Scenario 1.

To create misspecification, we exclude the fifth covariate when constructing the candidate models. As a result, the candidate model set consists of four nested linear models based on the first four covariates only, and these  four covariates are used in the nearest-neighbor matching step. This scenario evaluates performance when a relevant predictor is omitted from all candidate specifications.

\paragraph{Scenario 3: Low-dimensional non-nested models.}
The third scenario uses the same data-generating process as Scenario 2 but replaces the nested candidate model set with a non-nested one. Specifically, we use the first four covariates to construct all $15$ nonempty subsets and treat each subset as a candidate model. Matching is again based on these four covariates.

This scenario examines the impact of model uncertainty when the candidate models differ in structure rather than forming a nested sequence. It is therefore useful for assessing whether the proposed weighting scheme remains effective when the model space is richer and less structured.

\paragraph{Scenario 4: Nonlinear outcome structure.}
The fourth scenario examines robustness to nonlinear outcome-covariate relationships. The observed outcome is generated as
\begin{equation*}
\begin{aligned}
Y_i = {} & D_i \left[ \upsilon \left(1+\sum_{j=1}^{4} X_{i,j} + 0.5X_{i,5}^2\right)
+ \left(0.1+\sum_{j=1}^{5} 0.1X_{i,j}\right)\epsilon_{i}(1)  \right] \\
& + (1-D_i)\left[ \upsilon \left(0.5+\sum_{j=1}^{4} 0.5X_{i,j} + 0.25X_{i,5}^2\right)
+ \left(0.05+\sum_{j=1}^{5} 0.05X_{i,j}\right)\epsilon_{i}(0)  \right],\ i=1,\dots,n.
\end{aligned}
\end{equation*}

The generation of covariates, treatment, and errors follows Scenario 2. Unlike Scenarios 2 and 3, all five covariates are assumed to be observed and available. We therefore use all five covariates both to perform nearest-neighbor matching and to construct five linear nested candidate models.

This scenario evaluates the proposed method when the true relationship between the covariates and the outcome is nonlinear, whereas the candidate models are linear. It therefore provides a useful robustness check for the model-averaging procedure.

We vary $\upsilon$ to control the signal-to-noise ratio in each of Scenarios 1--4. Larger values of $\upsilon$ imply higher $R^2$ and therefore lower noise levels. Here, $R^2$ denotes the proportion of outcome variance explained by the covariate-dependent part of the data-generating process. Because its expression varies across scenarios, the  formulas are reported in Section~B.1 of the Supplementary Material. In each scenario, we choose $\upsilon$ so that $R^2$ takes values in $\{0.1,0.2,\ldots,0.9\}$. We consider sample sizes of $n=100$, $200$, and $300$, and evaluate the results at quantile levels $\tau=0.25$, $0.5$, and $0.75$.

Taken together, these four scenarios allow us to evaluate the proposed estimator across environments that differ in dimension, signal strength, misspecification, and functional form.

\subsection{Competing methods and performance measures}

To assess the finite-sample performance of the proposed estimator, we compare it with several methods representing model selection, model averaging, and full-model approaches. Performance is evaluated using  out-of-sample criteria. We compare the following seven methods:
\begin{itemize}
    \item \textbf{MAQTE.} Our proposed model-averaging estimator. The weight vector is selected by 5-fold cross-validation.

    \item \textbf{MSQTE.} A model-selection benchmark based on $K$-fold cross-validation. Specifically, we restrict the weight vector to $\widetilde{\mathcal{W}} = \{\bw^{(1)}, \bw^{(2)}, \ldots, \bw^{(M)}\}$,
    where $\bw^{(m)}$ is the $M \times 1$ unit vector with the $m$-th element equal to 1 and all remaining elements equal to 0. The selected model minimizes the cross-validation criterion in (\ref{cv.checkloss}) over $\widetilde{\mathcal{W}}$. Same as MAQTE, we set $K=5$. This benchmark allows us to assess whether model averaging improves upon selecting a single candidate model.

    \item \textbf{AIC.} An AIC-based model-selection benchmark. Following \citet{lu2015jackknife}, for model $m$ we define
    \begin{equation*}
    \mathrm{AIC}_m   =  2n \ln \left[ \frac{1}{n} \sum_{i=1}^{n}\rho_{\tau}\left\{\tilde{\alpha}_i - \hat{\Delta}^{(m)}(\tau;\mathbf{X}_i)\right\} \right]  + 2 \cdot 2(p_m+1),
    \end{equation*}
    where $p_m$ is the number of covariates included in model $m$. The AIC method selects the model with the smallest value of $\mathrm{AIC}_m$.

    \item \textbf{BIC.} A BIC-based model-selection benchmark. For model $m$, we define
    \begin{equation*}
    \mathrm{BIC}_m  =2n \ln \left[\frac{1}{n} \sum_{i=1}^{n}\rho_{\tau}\left\{\tilde{\alpha}_i -\hat{\Delta}^{(m)}(\tau;\bX_i)\right\}\right] + 2(p_m+1)\ln(n),
    \end{equation*}
    and select the model with the smallest value of $\mathrm{BIC}_m$.

    \item \textbf{SAIC.} A smoothed AIC model-averaging benchmark with weights  \[
    \hat{w}_m^{\mathrm{AIC}}=\frac{\exp\left(-\frac{1}{2}\mathrm{AIC}_m\right)}{\sum_{j=1}^{M}\exp\left(-\frac{1}{2}\mathrm{AIC}_j\right)},\qquad m=1,\ldots,M.
    \]
    \item \textbf{SBIC.} A smoothed BIC model-averaging benchmark with weights  \[
    \hat{w}_m^{\mathrm{BIC}}=\frac{\exp\left(-\frac{1}{2}\mathrm{BIC}_m\right)}{\sum_{j=1}^{M}\exp\left(-\frac{1}{2}\mathrm{BIC}_j\right)},\qquad m=1,\ldots,M.
    \]
    \item \textbf{FULL.} The estimator based on the largest candidate model.
\end{itemize}

\iffalse
Following \citet{lu2015jackknife}, we evaluate the competing methods using an out-of-sample prediction criterion. In each replication, after generating the training sample, we draw an independent test sample $\{Y_s, D_s, \bX_s\}_{s=1}^{200}$ from the same data-generating process. Because the data-generating process is known, we can generate both potential outcomes for each test observation and hence obtain the true individual CQTE, denoted by $\alpha_s^*$. For replication $r$, we define
\begin{equation*}
\mathrm{FPE}(r)=
\frac{1}{200}\sum_{s=1}^{200}
\rho_{\tau}\left(\alpha_s^*-\hat{\Delta}(\tau;\bX_s)\right)
\end{equation*}
for Scenario 1, and
\begin{equation*}
    \mathrm{rFPE}(r)=\frac{\mathrm{FPE}(r)}{\mathrm{FPE}_{\mathrm{oracle}}(r)}
\end{equation*}
for Scenarios 2--4, where $\mathrm{FPE}_{\mathrm{oracle}}(r)$ denotes the prediction error of the infeasible oracle benchmark, and $\hat{\Delta}(\tau;\bX_s)$ denotes the estimated CQTE obtained by one of the seven methods. We then report the Monte Carlo average of the corresponding criterion over the 300 replications, which we refer to as the Risk in the simulation study.
Smaller values of Risk indicate better out-of-sample predictive performance under the check loss.
\fi

Following \citet{lu2015jackknife}, we assess out-of-sample performance using the check-loss prediction error. In each replication $r$, after generating the training sample, we draw an independent test sample of size 200, $\{Y_s^{(r)}, D_s^{(r)}, \bX_s^{(r)}\}_{s=1}^{200}$, from the same data-generating process. Because the data-generating process is known, we can obtain both potential outcomes for each test observation and hence the true individual treatment contrast, denoted by $\alpha_s^{*(r)}$.
We then compute the out-of-sample prediction error for replication  $r$ as
\begin{equation*}
\mathrm{PE}(r)=\frac{1}{200}\sum_{s=1}^{200}\rho_{\tau}\left(\alpha_s^{*(r)}-\hat{\Delta}(\tau;\bX_s^{(r)})\right),
\end{equation*}
where $\hat{\Delta}(\tau;\bX_s^{(r)})$ is the CQTE estimate obtained by one of the seven aforementioned methods. In Scenario 1, we report Risk as the Monte Carlo average of $\mathrm{PE}(r)$ over 300 replications, because under the high-dimensional design the corresponding oracle benchmark is not available. In Scenarios 2--4, where an oracle benchmark can be evaluated in the simulation, we instead report the Risk Ratio
\begin{equation*}
    \mathrm{Risk\ Ratio}=\frac{\frac{1}{300}\sum_{r=1}^{300}\mathrm{PE}(r)}{\frac{1}{300}\sum_{r=1}^{300}\mathrm{PE}_{\mathrm{oracle}}(r)},
\end{equation*}
where $\mathrm{PE}_{\mathrm{oracle}}(r)$ is the oracle prediction error in replication $r$. Smaller values of Risk or Risk Ratio indicate better out-of-sample predictive performance under the check loss.

\subsection{Simulation Results}\label{sec:simulation-results}

\begin{figure}[htbp] %
  \centering
  \includegraphics[width=1\textwidth]{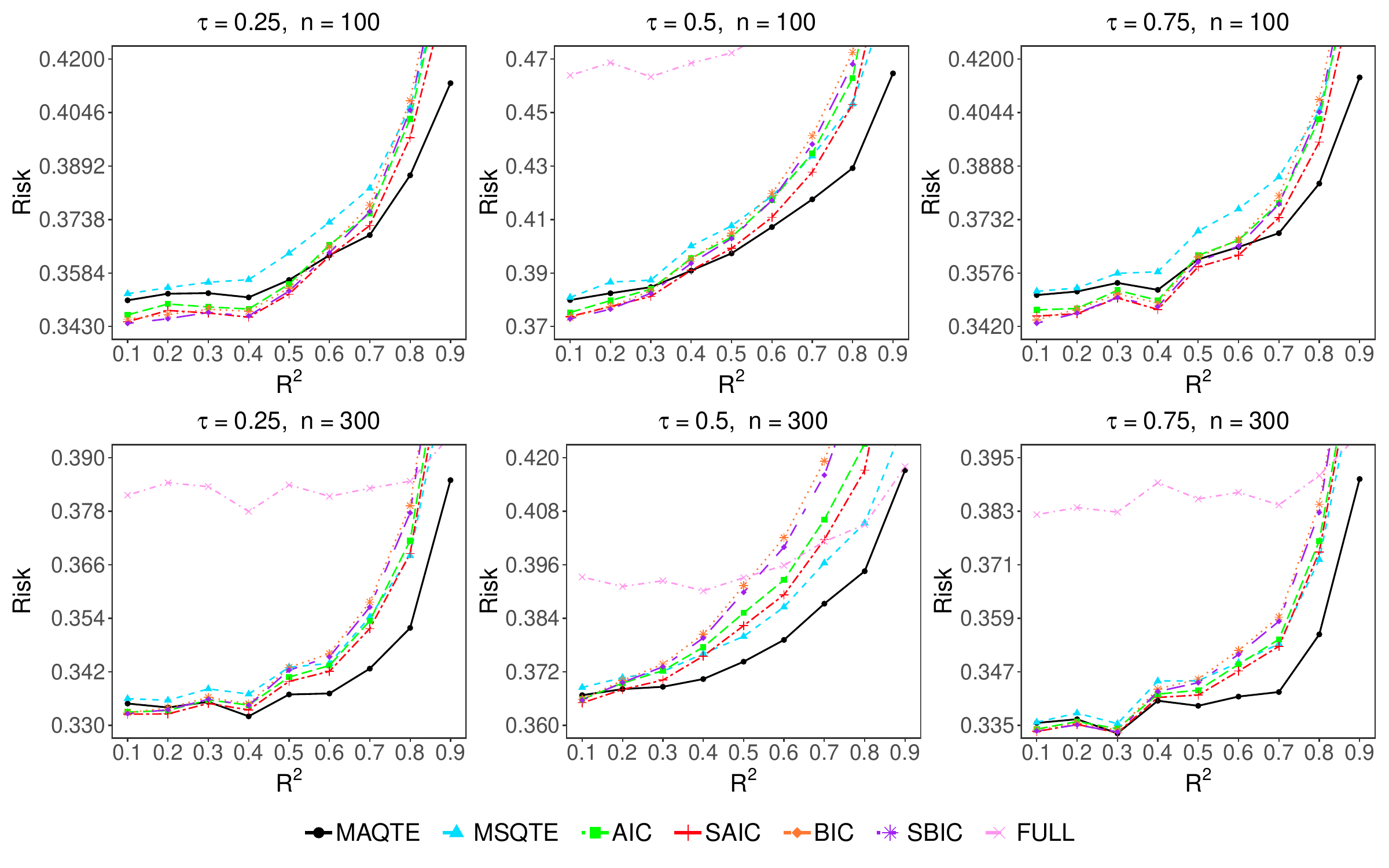}
  \caption{Simulation Results for Scenario 1.}
  \label{figure:Scenario1}
\end{figure}

\begin{figure}[htbp]
  \centering
  \includegraphics[width=1\textwidth]{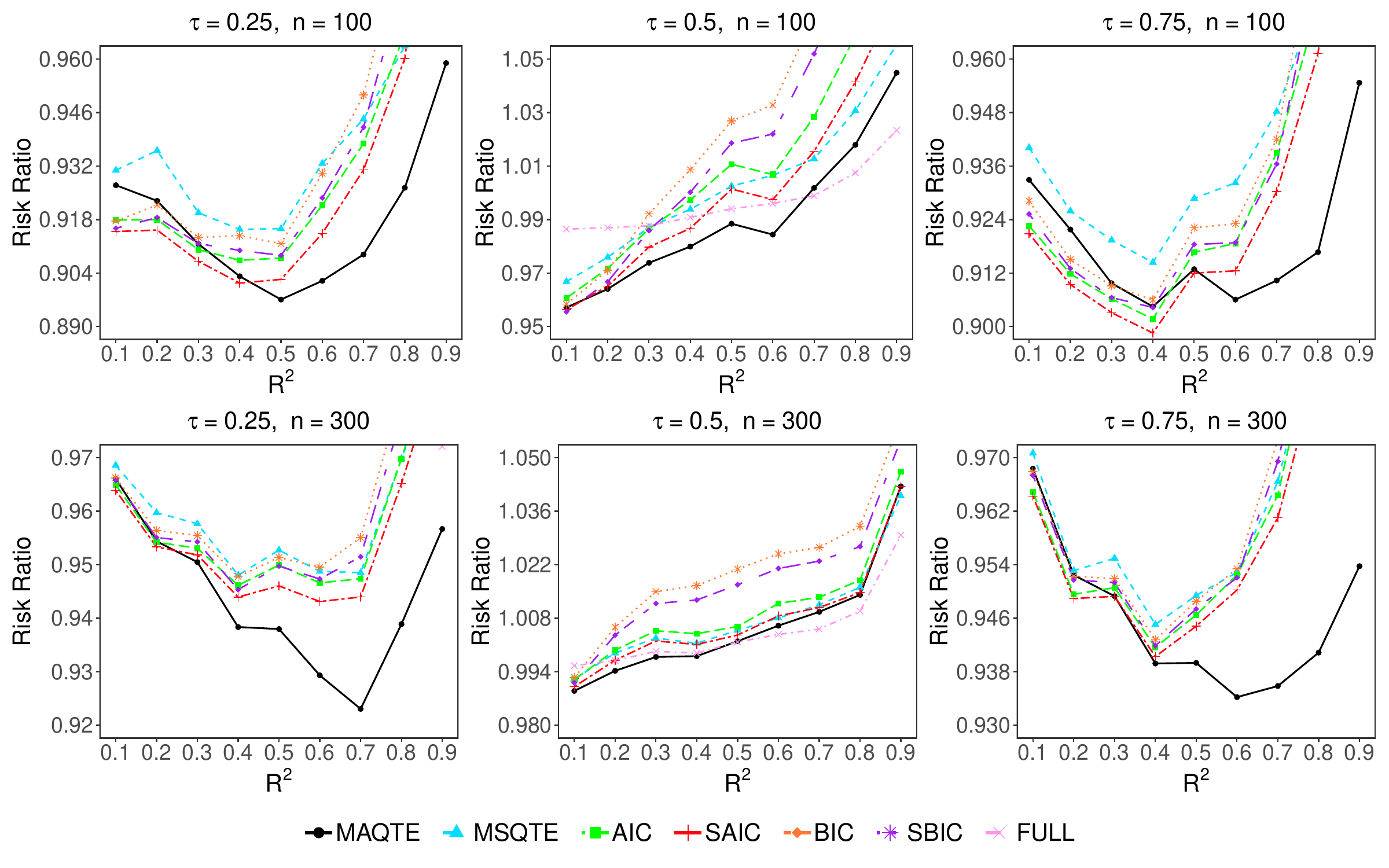}
  \caption{Simulation Results for Scenario 2.}
  \label{figure:Scenario2}
\end{figure}

\begin{figure}[htbp]
  \centering
  \includegraphics[width=1\textwidth]{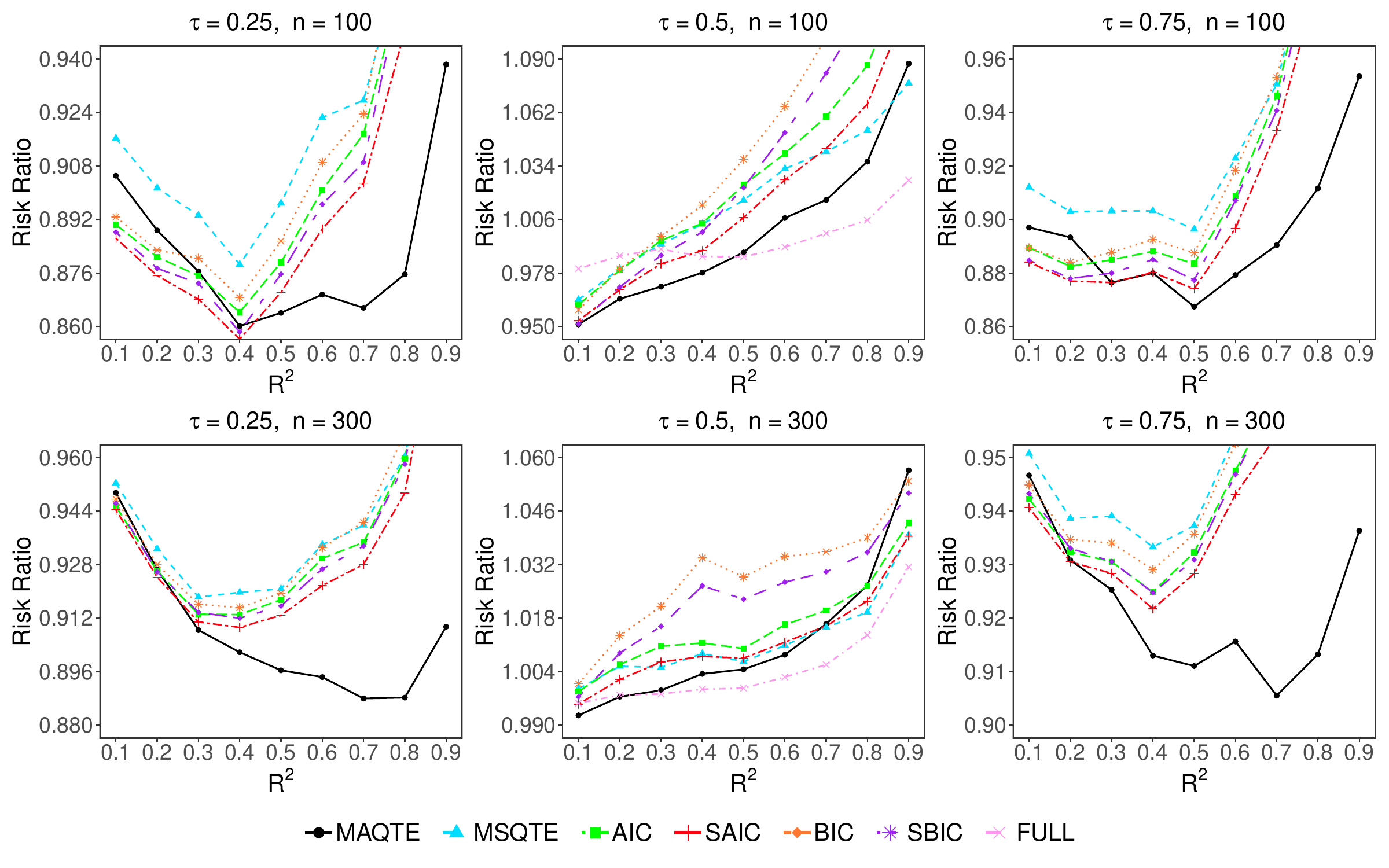}
  \caption{Simulation Results for Scenario 3.}
  \label{figure:Scenario3}
\end{figure}

\begin{figure}[htbp]
  \centering
  \includegraphics[width=1\textwidth]{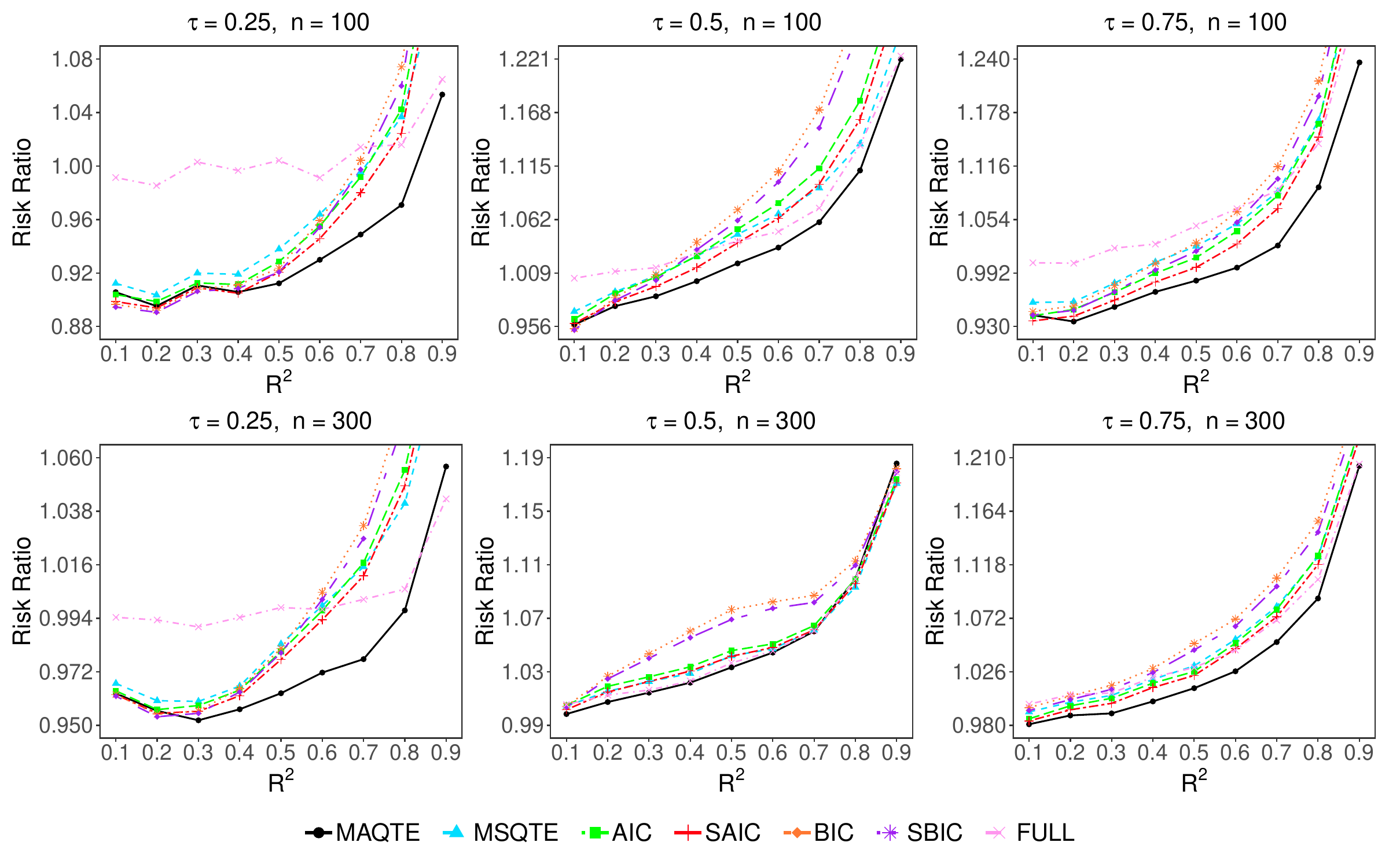}
  \caption{Simulation Results for Scenario 4.}
  \label{figure:Scenario4}
\end{figure}

Figures \ref{figure:Scenario1}--\ref{figure:Scenario4} respectively report the predictive risk across Scenarios 1--4 for $n=100$ and $n=300$. The results for $n=200$ are  similar and are reported in Figures S1--S4 of the Supplementary Material. Except for MAQTE, all the remaining methods sometimes exhibit such larger Risk or Risk Ratio values that exceed the displayed range, and therefore may not be fully represented in these figures.

Several patterns are consistent across scenarios. MAQTE tends to attain the lowest predictive risk in a majority of configurations and performs favorably overall relative to the competing methods. Its advantage is most evident at $\tau=0.25$ and $\tau=0.75$. At $\tau=0.5$, by contrast, the differences across methods are generally smaller, and in some configurations FULL performs slightly better than MAQTE. This suggests that the gains from MAQTE are more pronounced away from the center of the conditional distribution.

A stable ranking also appears within method classes. Among the model-selection methods, AIC generally outperforms BIC, while among the model-averaging methods, SAIC generally outperforms SBIC. These comparisons indicate that less conservative, more prediction-oriented criteria tend to perform better than their BIC-type counterparts in the simulation designs. We also note that MSQTE is generally less competitive and does not appear to be a consistently strong alternative.

As expected, predictive risk declines with sample size for all methods. However, the relative ranking of the methods changes little with $n$. The advantage of MAQTE is more significant at smaller sample sizes, suggesting that its relative gains are especially relevant in small samples.

The same broad conclusions hold across the four scenarios. There is little evidence of substantial case-specific reversals, and the qualitative ranking of the methods is largely preserved across designs. Overall, the simulation results provide consistent evidence in favor of MAQTE, particularly at the lower and upper quantiles and in smaller samples.

\section{Empirical Application: Job Corps}\label{sec:realdata}

We use the Job Corps  (JC) program \citep{schochet2008} as an empirical illustration because it poses a  targeting and service-allocation problem. JC  is a large federally funded residential training program for disadvantaged youth in the United States. For program administrators, the relevant question is not only whether the program raises earnings on average, but also which participants benefit and where those gains occur in the post-treatment earnings distribution. Gains concentrated in the lower tail would point to an equity-oriented role for the program, whereas gains concentrated at higher quantiles would suggest stronger effects for participants with better labor market prospects. More generally, linking treatment-effect heterogeneity across the earnings distribution to baseline characteristics can inform screening, counseling, and the allocation of limited program resources.

Our analysis uses the processed JC dataset provided by \citet{bodorycausalweight}, which is derived from the original National JC Study and contains 9,240 observations and a set of available variables.  Following the standard sample definition in that literature, we restrict attention to individuals with positive earnings in the third year after random assignment and the outcome variable $Y$ is the logarithm of weekly earnings in that year. The treatment indicator $D$ equals 1 for individuals who participated in any training during the first year after assignment and 0 otherwise. The dataset includes 20 pre-treatment covariates. We conduct a complete-case analysis and remove observations with missing values, leaving a final sample of $n=1,800$, including 1,284 treated observations and 516 control observations. This setting provides a useful empirical illustration of our framework because it combines rich pre-treatment covariates with a decision environment in which heterogeneity across the outcome distribution is directly relevant for program design.

To remove covariates that appear to be weakly related to the outcome,  we compute the correlation between each covariate and the outcome separately within the treatment and control groups, and rank the covariates by the sum of the absolute correlations across the two groups. We retain the covariates for which this combined measure exceeds 1.5. Detailed correlation results for all covariates are reported in Table S1 of the Supplementary Material.
The resulting set includes nine covariates: $X_1$, an indicator for female (1 if female, 0 otherwise); $X_2$, age (in years); $X_3$, years of education; $X_4$, a categorical measure of welfare receipt during childhood, taking values 1 (never), 2 (occasionally), 3 (about half the time), and 4 (most or all of the time); $X_5$, an indicator for white (1 if white, 0 otherwise); $X_6$, household size; $X_7$, an indicator for holding a high school degree (1 if yes, 0 otherwise); $X_8$, an indicator for black (1 if black, 0 otherwise); and $X_9$, a measure of health, taking values 1 (excellent), 2 (good), 3 (fair), and 4 (poor). These variables capture demographic characteristics, educational attainment, household background, and disadvantage, all of which are plausible determinants of earnings trajectories and treatment-effect heterogeneity.

Because the two potential outcomes, $Y_i(1)$ and $Y_i(0)$, cannot be jointly observed for the $i$-th observation, we use a data-guided simulation experiment  \citep{RollingYang2019,Zhao2024,Lina2025} to evaluate the competing estimators in a realistic setting. For each quantile level $\tau$, we take the largest candidate model as the benchmark and generate ``true'' potential outcomes, $Y_i^{\star}(1)$ and $Y_i^{\star}(0)$, by perturbing its estimated conditional quantile functions with centered i.i.d.\ noise. Specifically, we draw temporary errors, $\{\tilde{\varepsilon}_i(1,\tau)\}_{i=1}^n$ and $\{\tilde{\varepsilon}_i(0,\tau)\}_{i=1}^n$, from $N(0,\sigma_1^2(\tau))$ and $N(0,\sigma_0^2(\tau))$, respectively, and then recenter each sample so that its $\tau$-th sample quantile is zero. The resulting recentered errors are denoted by $\{\varepsilon_i(1,\tau)\}_{i=1}^n$ and $\{\varepsilon_i(0,\tau)\}_{i=1}^n$. Let $\varepsilon_i(\tau) = D_i \varepsilon_i(1,\tau) + (1-D_i)\varepsilon_i(0,\tau)$, then
$R^2 = [Var (Y_i^{\star}) - Var(\varepsilon_i(\tau))]/Var (Y_i^{\star})$. We choose $\sigma_1^2(\tau)$ and $\sigma_0^2(\tau)$ to achieve $R^2$ values of $0.3$, $0.5$, and $0.7$,  and construct the observed simulated outcome as
\[
Y_i^{\star} = D_i Y_i^{\star}(1) + (1-D_i)Y_i^{\star}(0),
\]
where $Y_i^{\star}(d) = \bX_i^\top \hat{\bbeta}_d(\tau) + \varepsilon_i(d,\tau), \ d=0,1$,
$\bX_i =(\bX_{i1},\dots,\bX_{i9})^\top$, and $\hat{\bbeta}_d (\tau)$ is the quantile regression coefficient estimates obtained from the largest model.
This design generates known individual treatment effects, $\alpha_i^{\star} = Y_i^{\star}(1) - Y_i^{\star}(0)$, which allows a direct comparison of the competing methods.

To create a challenging setting, we implement all methods under consideration using eight nested candidate models based on the first eight covariates $X_1$--$X_8$, with an intercept included in every specification, while the true treatment effects are generated using all nine covariates. Hence, all candidate models are misspecified by construction. For each $\tau$, we compare three model selection methods (MSQTE, AIC, and BIC), three model averaging methods (MAQTE, SAIC, and SBIC), and the largest candidate model (FULL). We randomly split the sample of $n=1{,}800$ into training and test subsamples, with training sample sizes of $n_{train}=600$, $900$, and $1,200$, and use the remaining observations as the test sample. Performance is assessed by out-of-sample prediction error on the test sample.  Model averaging weights are selected by 5-fold cross-validation. We repeat the sample split $300$ times and report average out-of-sample prediction errors.

\begin{table}[htbp]
\centering
\caption{ Out-of-sample prediction errors for the JC dataset  ($n_{train} = 1,200$).}
\label{tab:realdata}
\begin{tabular}{cccccccccc}
\toprule
$\tau$ & $R^2$ & \multicolumn{7}{c}{Methods} \\
\cmidrule{3-9}
& & MAQTE & SAIC & SBIC & MSQTE & AIC & BIC & FULL \\
\midrule
 & 0.3 & \textbf{0.3574} & \boxed{0.3576} & 0.3578 & 0.3580 & 0.3577 & 0.3579 & 0.3771 \\
0.25 & 0.5 & \textbf{0.2350} & \boxed{0.2360} & 0.2364 & 0.2365 & 0.2361 & 0.2365 & 0.2492 \\
 & 0.7 & \textbf{0.1563} & \boxed{0.1583} & 0.1590 & 0.1589 & 0.1585 & 0.1592 & 0.1668 \\
 & & & & & & & & \\
\addlinespace
 & 0.3 & \textbf{0.2632} & \boxed{0.2641} & 0.2654 & 0.2644 & 0.2642 & 0.2656 & 0.2642 \\
0.50 & 0.5 & \textbf{0.1738} & 0.1742 & 0.1752 & 0.1744 & 0.1743 & 0.1753 & \boxed{0.1740} \\
 & 0.7 & \boxed{0.1166} & 0.1170 & 0.1175 & 0.1171 & 0.1171 & 0.1176 & \textbf{0.1166} \\
 & & & & & & & & \\
\addlinespace
 & 0.3 & 0.2066 & \textbf{0.2062} & 0.2065 & 0.2072 & \boxed{0.2063} & 0.2065 & 0.2093 \\
0.75 & 0.5 & \boxed{0.1356} & \textbf{0.1355} & 0.1359 & 0.1360 & 0.1356 & 0.1359 & 0.1374 \\
 & 0.7 & \textbf{0.0881} & \boxed{0.0886} & 0.0888 & 0.0888 & 0.0887 & 0.0889 & 0.0893 \\
\bottomrule
\end{tabular}
\end{table}

Table \ref{tab:realdata} presents out-of-sample prediction errors for the JC dataset using $1,200$ training observations, and Tables S3--S4 in the Supplementary Material report the remaining results. In these tables, the minimum value is bolded and the second smallest value is boxed. The results reveal a consistent pattern across specifications. As $R^2$ increases, prediction errors decrease for all methods and quantile levels.  More importantly, MAQTE consistently performs at or near the top across specifications, achieving the lowest prediction error in most cases. SAIC appears to be the strongest competing model averaging method, while the FULL model performs less well at lower quantiles and becomes more competitive around the median. Taken together, these findings indicate that MAQTE offers a favorable balance of predictive accuracy and stability on this dataset.

To provide more actionable guidance for program administrators, we estimate MAQTE using the full sample and then use the fitted model to examine how treatment effects vary across the earnings distribution with baseline characteristics. We define a reference covariate vector by setting each continuous variable to its sample median and each categorical variable to its lowest-coded category. Starting from this reference point, we vary one covariate at a time while holding the others fixed. For continuous variables, we replace the reference value with the 25th or 75th percentile; for categorical variables, we consider the alternative categories. The 25th percentile, median, and 75th percentile for each variable are reported in Table S2 of the Supplementary Material.  We then plot the predicted CQTE curves for these covariate settings over quantiles $\tau = 0.1, 0.2, \dots, 0.9$. Accordingly, for a continuous covariate, each figure contains three CQTE curves corresponding to the reference setting and the low- and high-value settings, whereas for a categorical covariate, each figure contains one curve for each possible category.  The resulting comparisons are informative for program targeting because they show how treatment gains differ across the lower, middle, and upper parts of the earnings distribution and help identify the baseline characteristics most closely associated with treatment-effect heterogeneity.

\begin{figure}[htbp]
  \centering
  \includegraphics[width=1\textwidth]{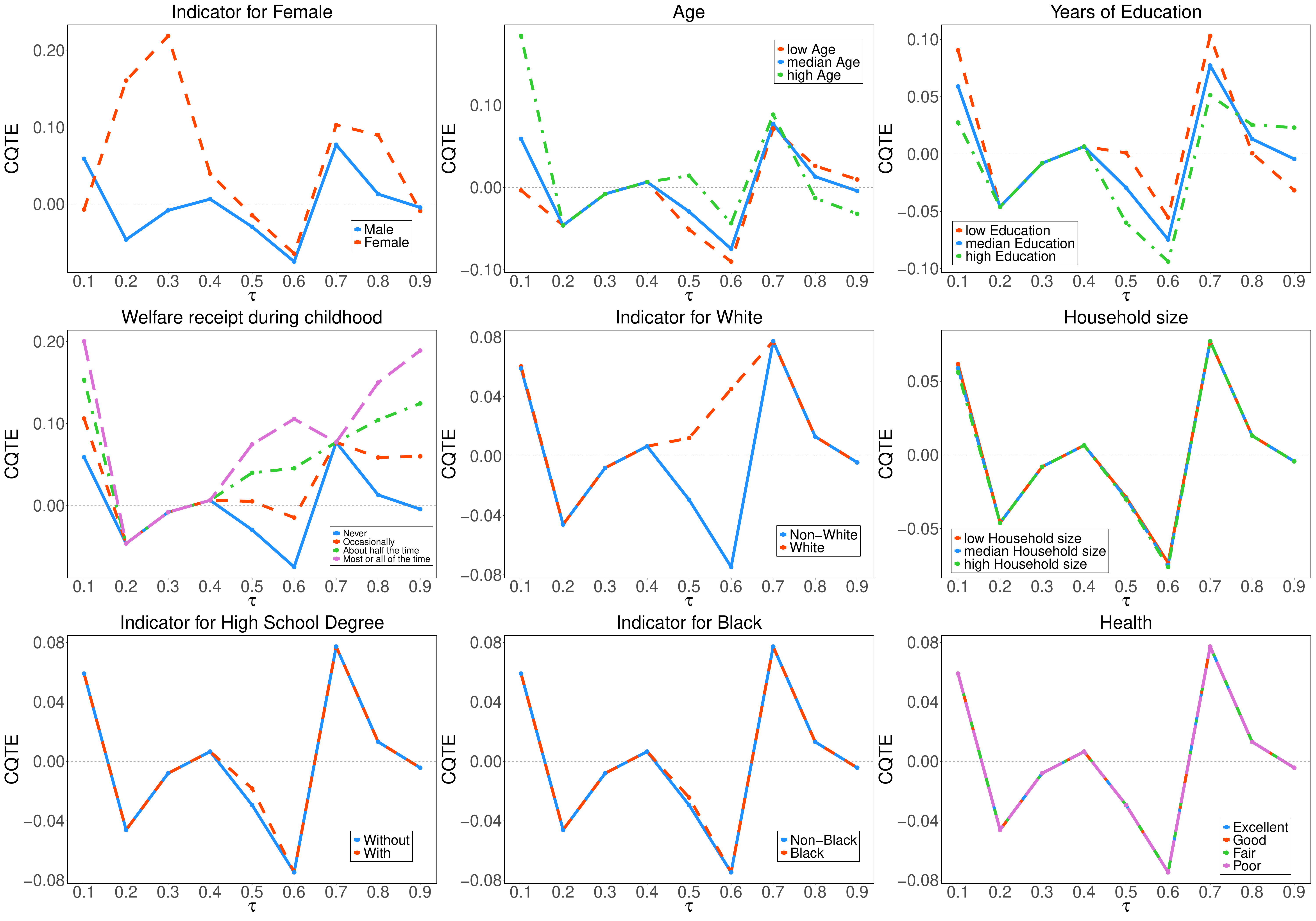} %
  \caption{Predicted model-averaged CQTE curves for selected baseline covariate profiles.}
  \label{figure:JCpre}
\end{figure}

Figure \ref{figure:JCpre} indicates that most CQTE curves share a broadly similar overall shape across baseline covariate settings, but the sources of heterogeneity differ across characteristics. For some covariates, the main difference lies in the overall level of the CQTE curve, so that one subgroup tends to exhibit larger or smaller treatment effects across most quantiles. For others, the relative position of the curves changes across quantiles, suggesting that the intervention operates differently at different points of the outcome distribution. In this sense, the heterogeneity is not purely a matter of one subgroup benefiting uniformly more than another; for several covariates, it also concerns where in the earnings distribution the program appears to matter most.

Gender and childhood welfare exposure are most consistent with the first type of heterogeneity. The CQTE curves indicate that female participants tend to exhibit larger treatment effects than male participants across most of the quantile range. Likewise, participants with greater childhood welfare exposure tend to show systematically larger CQTEs than those with less exposure. In both cases, the subgroup-specific curves differ mainly through relatively stable upward or downward shifts, rather than through major reversals in their ranking across quantiles. This suggests that gender and childhood welfare exposure are more informative about the overall magnitude of expected gains than about the specific location of those gains within the earnings distribution.

%The gender pattern suggests that the program generates broadly stronger returns for women than for men, not only at a single point of the distribution but across a wide range of earnings outcomes. This is consistent with the interpretation that female participants may face constraints or labor-market barriers that the intervention is particularly effective in relaxing, thereby producing more consistently positive gains across quantiles \citep{CardKluveWeber2018}.

%A similar interpretation applies to childhood welfare exposure. The fact that individuals with greater childhood welfare exposure tend to exhibit uniformly higher CQTEs suggests that the program may be especially valuable for participants with greater early-life disadvantage. Rather than altering only one specific segment of the earnings distribution for this group, the intervention appears to raise expected gains more broadly. This pattern is consistent with a compensatory interpretation in which individuals exposed to greater childhood disadvantage have more scope to benefit from program support \citep{Heckman2006,CunhaHeckman2007JHR}. In this sense, childhood welfare exposure seems to identify participants with systematically higher expected returns overall.

The age patterns are consistent with the second type of heterogeneity. In particular, older participants tend to exhibit relatively larger CQTEs at lower quantiles, whereas younger participants display relatively larger CQTEs at higher quantiles. Because the CQTE curves for different age groups change relative position across quantiles, age appears to shape the distributional profile of program gains rather than simply shifting the entire effect curve up or down. This suggests that the intervention may play different roles at different stages of the life cycle. For older participants, the gains are concentrated more strongly in the lower tail, indicating a more protective or stabilizing effect against persistently low earnings. For younger participants, by contrast, the gains emerge more clearly at higher quantiles, which is more consistent with the program facilitating upward mobility for individuals who are better positioned to translate program support into stronger labor-market outcomes. From a policy perspective, this means that age may be more informative for understanding the form of expected gains than for identifying a single age group with uniformly larger returns.

A similar point applies to education. The CQTE curves suggest that participants with lower levels of education tend to exhibit relatively larger gains in the lower tail of the earnings distribution, while participants with higher levels of education show larger gains at middle and upper quantiles. This pattern indicates that education does not simply divide the sample into high-return and low-return groups. Rather, education seems to affect how program benefits are translated into earnings outcomes along different parts of the distribution. One possible interpretation is that individuals with less schooling benefit most when the program helps them avoid remaining in the lower tail of the earnings distribution, while individuals with more schooling may be better able to convert the intervention into gains at middle or higher quantiles because they face fewer barriers in turning program resources into stable employment or higher-paying opportunities. Under this interpretation, education captures differences in the mechanism through which the program generates returns, not just differences in the average magnitude of those returns.

The coexistence of positive and negative CQTEs should also be interpreted carefully. It does not necessarily imply that the program is beneficial for some individuals and harmful for others in a simple person-by-person sense. Rather, CQTEs compare corresponding positions in the treated and untreated outcome distributions, so positive and negative values indicate that the intervention reshapes the earnings distribution in a non-uniform way \citep{BitlerGelbachHoynes2006,firpo2007}. In other words, the program does not appear to shift the entire distribution upward by the same amount. Instead, it generates gains in some parts of the distribution while leaving other parts unchanged or relatively weaker. Such a pattern may arise for several reasons, including short-run adjustment costs, heterogeneous capacity to benefit from the intervention, or a concentration of gains among participants located at specific parts of the earnings distribution. For this reason, negative CQTEs should be interpreted as evidence of limited or relatively adverse distributional effects at particular quantiles, rather than as direct proof of harm to a clearly identified group of individuals.

In the Supplementary Material, Figures S5--S13 also present the subgroup-specific CQTEs together with scatter plots and box plots for the original sample, and the overall patterns are consistent with those shown in Figure \ref{figure:JCpre}. Taken together, these results suggest that baseline covariates differ in the kind of information they provide for program evaluation and policy design. Our model averaging approach  provides robust and accurate predictive performance.
%Gender and childhood welfare exposure appear most useful for identifying subgroups with systematically stronger expected gains overall, since their heterogeneity is expressed primarily through level differences in the CQTE curves. By contrast, age and education seem more informative for understanding where in the earnings distribution the intervention is likely to be most effective, since their effects are expressed through changes in the relative position of the CQTE curves across quantiles. This distinction is important for program administration: some covariates are useful for targeting participation, whereas others are more useful for tailoring program expectations and support strategies across different participant profiles.

\section{Concluding Remarks}\label{sec:discussion}

This paper examines how to estimate CQTEs when the underlying outcome specification is uncertain. In many empirical settings, conclusions about who benefits from treatment, and by how much, depend not only on treatment effect heterogeneity across the outcome distribution but also on modeling choices such as covariate selection, interaction terms, and functional form. A single-model approach can therefore give a misleading sense of precision. To address this issue, we propose a model averaging framework that combines information across candidate models using data-driven weights, providing a more robust way to estimate distributional treatment effects when no single specification can be treated as definitive.

Our results show that explicitly accounting for model uncertainty matters both methodologically and substantively. The proposed approach is supported by theory and performs well in simulations, particularly when model uncertainty is substantial. The empirical analysis further illustrates how incorporating model uncertainty can enrich the assessment of treatment-effect heterogeneity across quantiles and provide useful guidance for policy evaluation and targeted intervention design. More broadly, the paper highlights that credible distributional analysis should address not only heterogeneity in outcomes, but also uncertainty in the models used to measure that heterogeneity.

Several extensions would be useful in future research. In particular, it would be valuable to adapt the framework to settings with  high-dimensional covariates and dynamic treatment regimes. It would also be of interest to integrate the model averaging idea with more flexible machine-learning-based candidate models, thereby broadening its applicability to richer empirical environments.

\bibliographystyle{asa}      % basic style, author-year citations

%\bibliography{reference}   % name your BibTeX data base

\begin{thebibliography}{43}
\newcommand{\enquote}[1]{``#1''}
\expandafter\ifx\csname natexlab\endcsname\relax\def\natexlab#1{#1}\fi

\bibitem[{Abadie(2002)}]{Abadie2002}
Abadie, A. (2002), \enquote{Bootstrap tests for distributional treatment
  effects in instrumental variable models,} \textit{Journal of the American
  Statistical Association}, 97, 284--292.

\bibitem[{Abadie et~al.(2002)Abadie, Angrist, and
  Imbens}]{AbadieAngristImbens2002}
Abadie, A., Angrist, J.~D., and Imbens, G.~W. (2002), \enquote{Instrumental
  variable estimates of the effect of subsidized training on the quantiles of
  trainee earnings,} \textit{Econometrica}, 70, 91--117.

\bibitem[{Abadie and Imbens(2006)}]{imbens2006}
Abadie, A. and Imbens, G.~W. (2006), \enquote{Large sample properties of
  matching estimators for average treatment effects,} \textit{Econometrica},
  74, 235--267.

\bibitem[{Abadie and Imbens(2011)}]{imbens2011}
--- (2011), \enquote{Bias-corrected matching estimators for average treatment
  effects,} \textit{Journal of Business \& Economic Statistics}, 29, 1--11.

\bibitem[{Ando and Li(2014)}]{ando2014}
Ando, T. and Li, K.~C. (2014), \enquote{A model-averaging approach for
  high-dimensional regression,} \textit{Journal of the American Statistical
  Association}, 109, 254--265.

\bibitem[{Bitler et~al.(2006)Bitler, Gelbach, and
  Hoynes}]{BitlerGelbachHoynes2006}
Bitler, M.~P., Gelbach, J.~B., and Hoynes, H.~W. (2006), \enquote{What mean
  impacts miss: {D}istributional effects of welfare reform experiments,}
  \textit{American Economic Review}, 96, 988--1012.

\bibitem[{Bodory and Huber(2022)}]{bodorycausalweight}
Bodory, H. and Huber, M. (2022), \textit{causalweight: Estimation methods for
  causal inference based on inverse probability weighting}, r package version
  1.0.3.

\bibitem[{Card et~al.(2018)Card, Kluve, and Weber}]{CardKluveWeber2018}
Card, D., Kluve, J., and Weber, A. (2018), \enquote{What works? {A} meta
  analysis of recent active labor market program evaluations,} \textit{Journal
  of the European Economic Association}, 16, 894--931.

\bibitem[{Chen et~al.(2026)Chen, Liao, and Xu}]{jma.ijoc:2026}
Chen, Z., Liao, J., and Xu, W. (2026), \enquote{An efficient jackknife model
  averaging method,} \textit{INFORMS Journal on Computing}, in press.

\bibitem[{Cheng et~al.(2022)Cheng, Feng, Huang, and Liu}]{ChengLiu2022}
Cheng, C., Feng, X., Huang, J., and Liu, X. (2022), \enquote{Regularized
  projection score estimation of treatment effects in high-dimensional quantile
  regression,} \textit{Statistica Sinica}, 32, 23--41.

\bibitem[{Chernozhukov and Hansen(2005)}]{Chernozhukov2005}
Chernozhukov, V. and Hansen, C. (2005), \enquote{An {IV} model of quantile
  treatment effects,} \textit{Econometrica}, 73, 245--261.

\bibitem[{Chernozhukov and Hansen(2006)}]{Chernozhukov2006}
--- (2006), \enquote{Instrumental quantile regression inference for structural
  and treatment effect models,} \textit{Journal of Econometrics}, 132,
  491--525.

\bibitem[{Chernozhukov and Hansen(2008)}]{Chernozhukov2008}
--- (2008), \enquote{Instrumental variable quantile regression: {A} robust
  inference approach,} \textit{Journal of Econometrics}, 142, 379--398.

\bibitem[{Firpo(2007)}]{firpo2007}
Firpo, S. (2007), \enquote{Efficient semiparametric estimation of quantile
  treatment effects,} \textit{Econometrica}, 75, 259--276.

\bibitem[{Fr{\"o}lich and Melly(2013)}]{FrolichMelly2013}
Fr{\"o}lich, M. and Melly, B. (2013), \enquote{Unconditional quantile treatment
  effects under endogeneity,} \textit{Journal of Business \& Economic
  Statistics}, 31, 346--357.

\bibitem[{Giessing and Wang(2023)}]{giessing2023}
Giessing, A. and Wang, J. (2023), \enquote{Debiased inference on heterogeneous
  quantile treatment effects with regression rank scores,} \textit{Journal of
  the Royal Statistical Society: Series B (Statistical Methodology)}, 85,
  1561--1588.

\bibitem[{Gu et~al.(2025)Gu, Liu, and Zhang}]{zhang.ijoc:2025}
Gu, D., Liu, Q., and Zhang, X. (2025), \enquote{Model averaging under flexible
  loss functions,} \textit{INFORMS Journal on Computing}, 37, 1605--1623.

\bibitem[{Hansen(2007)}]{Hansen2007}
Hansen, B.~E. (2007), \enquote{Least squares model averaging,}
  \textit{Econometrica}, 75, 1175--1189.

\bibitem[{Hansen(2008)}]{Hansen2008ma}
--- (2008), \enquote{Least squares forecast averaging,} \textit{Journal of
  Econometrics}, 146, 342--350.

\bibitem[{Hansen and Racine(2012)}]{hansen2012}
Hansen, B.~E. and Racine, J. (2012), \enquote{Jackknife model averaging,}
  \textit{Journal of Econometrics}, 167, 38--46.

\bibitem[{Heckman(2006)}]{Heckman2006}
Heckman, J.~J. (2006), \enquote{Skill formation and the economics of investing
  in disadvantaged children,} \textit{Science}, 312, 1900--1902.

\bibitem[{Jiang et~al.(2023)Jiang, Phillips, Tao, and Zhang}]{jiang2023}
Jiang, L., Phillips, P. C.~B., Tao, Y., and Zhang, Y. (2023),
  \enquote{Regression-adjusted estimation of quantile treatment effects under
  covariate-adaptive randomizations,} \textit{Journal of Econometrics}, 234,
  758--776.

\bibitem[{Kallus et~al.(2024)Kallus, Mao, and Uehara}]{kallus2024}
Kallus, N., Mao, X., and Uehara, M. (2024), \enquote{Localized debiased machine
  learning: {E}fficient inference on quantile treatment effects and beyond,}
  \textit{Journal of Machine Learning Research}, 25, 1--59.

\bibitem[{Lee and Shin(2023)}]{Lee2023}
Lee, J.~H. and Shin, Y. (2023), \enquote{Complete subset averaging for quantile
  regressions,} \textit{Econometric Theory}, 39, 146--188.

\bibitem[{Lehrer and Xie(2022)}]{xie.ms:2022}
Lehrer, S.~F. and Xie, T. (2022), \enquote{The bigger picture: {C}ombining
  econometrics with analytics improves forecasts of movie success,}
  \textit{Management Science}, 68, 189--210.

\bibitem[{Li et~al.(2026)Li, Fei, Yang, and Zhang}]{Lina2025}
Li, N., Fei, Y., Yang, Y., and Zhang, X. (2026), \enquote{Averaging estimators
  of heterogeneous treatment effects under additive models,}
  \textit{Econometric Theory}, 42, 1194--1227.

\bibitem[{Liao et~al.(2019)Liao, Zong, Zhang, and Zou}]{liao2019}
Liao, J., Zong, X., Zhang, X., and Zou, G. (2019), \enquote{Model averaging
  based on leave-subject-out cross-validation for vector autoregressions,}
  \textit{Journal of Econometrics}, 209, 35--60.

\bibitem[{Liao et~al.(2021)Liao, Zou, Gao, and Zhang}]{Liao2021}
Liao, J., Zou, G., Gao, Y., and Zhang, X. (2021), \enquote{Model averaging
  prediction for time series models with a diverging number of parameters,}
  \textit{Journal of Econometrics}, 223, 190--221.

\bibitem[{Lu and Su(2015)}]{lu2015jackknife}
Lu, X. and Su, L. (2015), \enquote{Jackknife model averaging for quantile
  regressions,} \textit{Journal of Econometrics}, 188, 40--58.

\bibitem[{Rolling and Yang(2014)}]{Yang2014}
Rolling, C.~A. and Yang, Y. (2014), \enquote{Model selection for estimating
  treatment effects,} \textit{Journal of the Royal Statistical Society: Series
  B (Statistical Methodology)}, 76, 749--769.

\bibitem[{Rolling et~al.(2019)Rolling, Yang, and Velez}]{RollingYang2019}
Rolling, C.~A., Yang, Y., and Velez, D. (2019), \enquote{Combining estimates of
  conditional treatment effects,} \textit{Econometric Theory}, 35, 1089--1110.

\bibitem[{Rosenbaum and Rubin(1985)}]{RosenbaumRubin1985}
Rosenbaum, P.~R. and Rubin, D.~B. (1985), \enquote{Constructing a control group
  using multivariate matched sampling methods that incorporate the propensity
  score,} \textit{The American Statistician}, 39, 33--38.

\bibitem[{Schochet et~al.(2008)Schochet, Burghardt, and
  McConnell}]{schochet2008}
Schochet, P.~Z., Burghardt, J., and McConnell, S. (2008), \enquote{Does Job
  Corps work? {I}mpact findings from the national Job Corps study,}
  \textit{American Economic Review}, 98, 1864--1886.

\bibitem[{Tu and Wang(2025)}]{Tu2025}
Tu, Y. and Wang, S. (2025), \enquote{Quantile prediction with factor-augmented
  regression: {S}tructural instability and model uncertainty,} \textit{Journal
  of Econometrics}, 249, 105999.

\bibitem[{Wan et~al.(2010)Wan, Zhang, and Zou}]{wan2010least}
Wan, A. T.~K., Zhang, X., and Zou, G. (2010), \enquote{Least squares model
  averaging by {M}allows criterion,} \textit{Journal of Econometrics}, 156,
  277--283.

\bibitem[{Wang et~al.(2021)Wang, Zhang, Wan, You, and Zou}]{wang2021}
Wang, M., Zhang, X., Wan, A. T.~K., You, K., and Zou, G. (2021),
  \enquote{Jackknife model averaging for high-dimensional quantile regression,}
  \textit{Biometrics}, 79, 178--189.

\bibitem[{Wei et~al.(2025)Wei, Yang, Chen, and Zhang}]{Wei2025}
Wei, Y., Yang, G., Chen, Z., and Zhang, X. (2025), \enquote{Model averaging for
  treatment effect estimation with heterogeneity and heteroskedasticity,}
  \textit{Econometric Theory}, 41, 1468--1505.

\bibitem[{Yang and Zhang(2023)}]{ZhangYang2023}
Yang, S. and Zhang, Y. (2023), \enquote{Multiply robust matching estimators of
  average and quantile treatment effects,} \textit{Scandinavian Journal of
  Statistics}, 50, 235--265.

\bibitem[{Yang(2001)}]{yang2001}
Yang, Y. (2001), \enquote{Adaptive regression by mixing,} \textit{Journal of
  the American Statistical Association}, 96, 574--588.

\bibitem[{You et~al.(2024)You, Wang, and Zou}]{you2024quantile}
You, K., Wang, M., and Zou, G. (2024), \enquote{Jackknife model averaging for
  composite quantile regression,} \textit{Journal of Systems Science and
  Complexity}, 37, 1604--1637.

\bibitem[{Zhang and Liu(2023)}]{zhang2023}
Zhang, X. and Liu, C.~A. (2023), \enquote{Model averaging prediction by
  {K}-fold cross validation,} \textit{Journal of Econometrics}, 235, 280--301.

\bibitem[{Zhao et~al.(2024)Zhao, Zhang, Zou, Wan, and Tso}]{Zhao2024}
Zhao, Z., Zhang, X., Zou, G., Wan, A. T.~K., and Tso, G. K.~F. (2024),
  \enquote{Model averaging for estimating treatment effects,} \textit{Annals of
  the Institute of Statistical Mathematics}, 76, 73--92.

\bibitem[{Zhao et~al.(2025)Zhao, Zhao, and Wang}]{Zhao2025}
Zhao, Z., Zhao, L., and Wang, Y. (2025), \enquote{Model averaging for
  heterogeneous treatment effects via proximity matching,} \textit{Symmetry},
  17, 1304.

\end{thebibliography}

\end{document}